\documentclass[11pt,a4paper]{article}
\usepackage[T1]{fontenc}
\usepackage{lmodern}
\usepackage[margin=25mm]{geometry}
\usepackage{amsmath,amssymb}
\usepackage{graphicx,booktabs,placeins}
\usepackage{microtype}
\usepackage[font=small,labelfont=bf,labelsep=period]{caption}
\usepackage[numbers]{natbib}
\usepackage{tocloft}
\usepackage[hidelinks,bookmarksnumbered]{hyperref}
\usepackage{bookmark}
\hypersetup{
  pdftitle={Scalable Wannier Hamiltonian learning with long-range electrostatics for dynamically disordered materials},
  pdfauthor={Haobo Wang, Fan Zheng}
}
\title{\Large\bfseries Scalable Wannier Hamiltonian learning with long-range\\
electrostatics for dynamically disordered materials}
\author{Haobo Wang\textsuperscript{1,2} and Fan Zheng\textsuperscript{1,2,*}\\[0.45em]
  \small\textsuperscript{1}State Key Laboratory of Quantum Functional Materials,\\
  \small ShanghaiTech University, Shanghai 201210, China\\
  \small\textsuperscript{2}School of Physical Science and Technology,\\
  \small ShanghaiTech University, Shanghai 201210, China\\[0.25em]
  \small\textsuperscript{*}\href{mailto:zhengfan@shanghaitech.edu.cn}{zhengfan@shanghaitech.edu.cn}}
\date{}

\begin{document}
\frenchspacing
\raggedbottom
\addtocontents{toc}{\protect\setcounter{tocdepth}{0}}
\pdfbookmark[0]{Main text}{paper}
\maketitle

\begin{abstract}
Machine-learned electronic Hamiltonians enable large-scale electronic-structure simulations, but achieving both accuracy and scalability in dynamically disordered bulk materials remains challenging. Here, we develop a scalable computational framework using methylammonium lead iodide (MAPbI$_3$) as an example. By combining a Wannier Hamiltonian model with a machine-learned interatomic potential, this framework enables molecular dynamics simulations and Hamiltonian prediction for systems exceeding one million atoms. We design a graph neural network that integrates local atomic environments and long-range electrostatics, achieving accurate Hamiltonian predictions across supercells of different sizes and shapes. Our results demonstrate that long-range electrostatic interactions are critical for accurately predicting the electronic structure of dynamically disordered materials such as MAPbI$_3$ supercells. We further calculate electronic band gaps and optical absorption spectra at a finite temperature with spin-orbit coupling. It illustrates the potential of our approach to investigating structure--property relationships in dynamically disordered materials.
\end{abstract}

\section{Introduction}
\label{sec:introduction}
Density functional theory (DFT) is widely used to predict electronic structure, but its computational cost limits accessible system sizes and the sampling of finite-temperature configurations. Machine learning offers a promising route to overcome these limitations. Graph neural networks (GNNs) have been used to predict crystal properties in CGCNN~\cite{Xie2018CGCNN} and MEGNet~\cite{Chen2019MEGNet}, and electronic and phonon densities of states in Mat2Spec~\cite{Kong2022Mat2Spec}.
One approach is to obtain a tight-binding electronic Hamiltonian through a GNN by fitting its band structure (i.e., eigenenergies) to DFT results~\cite{Wang2026GPUTB2}.
Other approaches learn either charge
densities~\cite{Jorgensen2022Density} or
potentials~\cite{Xia2026LocalPotential}
from DFT calculations. In particular, machine-learned Hamiltonians in localized-orbital representations establish a direct mapping from atomic structures to Hamiltonian matrix elements~\cite{Schutt2019SchNOrb,Li2022DeepH}. These Hamiltonians contain the electronic information needed to predict band structures and related properties without self-consistent DFT calculations.
More importantly, the localized basis enables linear-scaling Hamiltonian construction when a finite interaction cutoff is employed. Recent advances in machine-learned Hamiltonians have substantially improved accuracy and efficiency of electronic structure calculations. Equivariant graph neural networks, including DeepH-E3~\cite{Gong2023DeepHE3}, HamGNN~\cite{Zhong2023HamGNN}, QHNet~\cite{Yu2023QHNet}, and MACE-H~\cite{Qian2026MACEH}, enable symmetry-consistent predictions of Hamiltonians in localized atomic-orbital-type representations. In parallel, Wannier functions provide an orthonormal, localized basis tailored to selected electronic bands, facilitating the construction and solution of effective Hamiltonians for large systems~\cite{Marzari2012Wannier}. Recent Wannier-based approaches have integrated machine-learned force fields with Hamiltonian prediction for large-scale electronic structure calculations (WANDER)~\cite{Qi2025WANDER} and nonadiabatic carrier dynamics (DHNet)~\cite{Cao2025DHNet}.

In order to apply to large-scale calculations, most of the above networks are trained on relatively small-size but diverse systems, and then they are extrapolated to large systems.
This relies on the assumption that Hamiltonian matrix elements,
particularly in spatially localized orbital representations,
depend exclusively on nearby atomic environments.
Although the nearsightedness principle of electronic matter~\cite{Prodan2005Nearsightedness}
supports local descriptions of many electronic properties,
distant charge and polarization distributions may give rise
to long-range electrostatic potentials that extend beyond
the finite receptive fields of local GNNs. Therefore, the extrapolation to large systems needs close attention. For example, long-range contributions owing to polarization or interfacial dipoles can spatially shift onsite energies, thereby affecting band gaps and band-edge states. For machine-learned interatomic potentials (MLIP), strategies including Ewald-based message passing~\cite{Kosmala2023EwaldMP}, variational charge equilibration~\cite{Shaidu2024ChargeEquilibration}, and latent Ewald summation (LES)~\cite{Cheng2025LES} are used for long-range interactions. For Hamiltonian learning, approaches including HamGNN-LR~\cite{Zhong2026HamGNNLR} and DeepH-Polar~\cite{Zhou2026DeepHPolar} have further incorporated long-range electrostatics and polarization into machine-learned Hamiltonians for polar and heterogeneous systems. However, we find that the long-range effect also plays a role in bulk systems, particularly in materials with soft lattices. Its influence becomes more pronounced with increasing system size and thermal fluctuations. Although these bulk systems do not contain explicit interfaces and their overall polarization may average to zero during finite-temperature dynamics, fluctuations in local charges and dipoles can still induce long-range electrostatic effects on the Hamiltonian. Accurately capturing the interplay between local structure and long-range electrostatics while maintaining transferability across system sizes therefore remains an important challenge.

Here, we develop a multiscale electronic-structure framework that combines a long-range revised Wannier Hamiltonian model with machine-learned molecular dynamics (MLMD). This framework enables molecular dynamics and real-time electronic Hamiltonian inference for systems exceeding one million atoms. The machine-learned Wannier Hamiltonian (MLWH) model is designed to include short-range interactions, long-range electrostatic interactions and a volume-dependent energy shift to reproduce the DFT-Wannier calculated Hamiltonian. Using MAPbI$_3$ as a prototype system, we assess prediction accuracy and transferability across various supercell sizes and shapes, and investigate the effects of long-range electrostatics on electronic gaps, band-edge eigenstates, and optical properties. Without such long-range interactions, the extrapolation from the short-range model to large systems with different sizes will be inaccurate. The full framework provides a scalable strategy for electronic-structure modeling in complex dynamically disordered bulk materials.

\section{Results}

\subsection{Machine-learned Wannier Hamiltonian with long-range interaction}
\label{sec:results_hamiltonian}

\begin{figure}[htbp]
    \centering
    \includegraphics[width=1.0\linewidth]{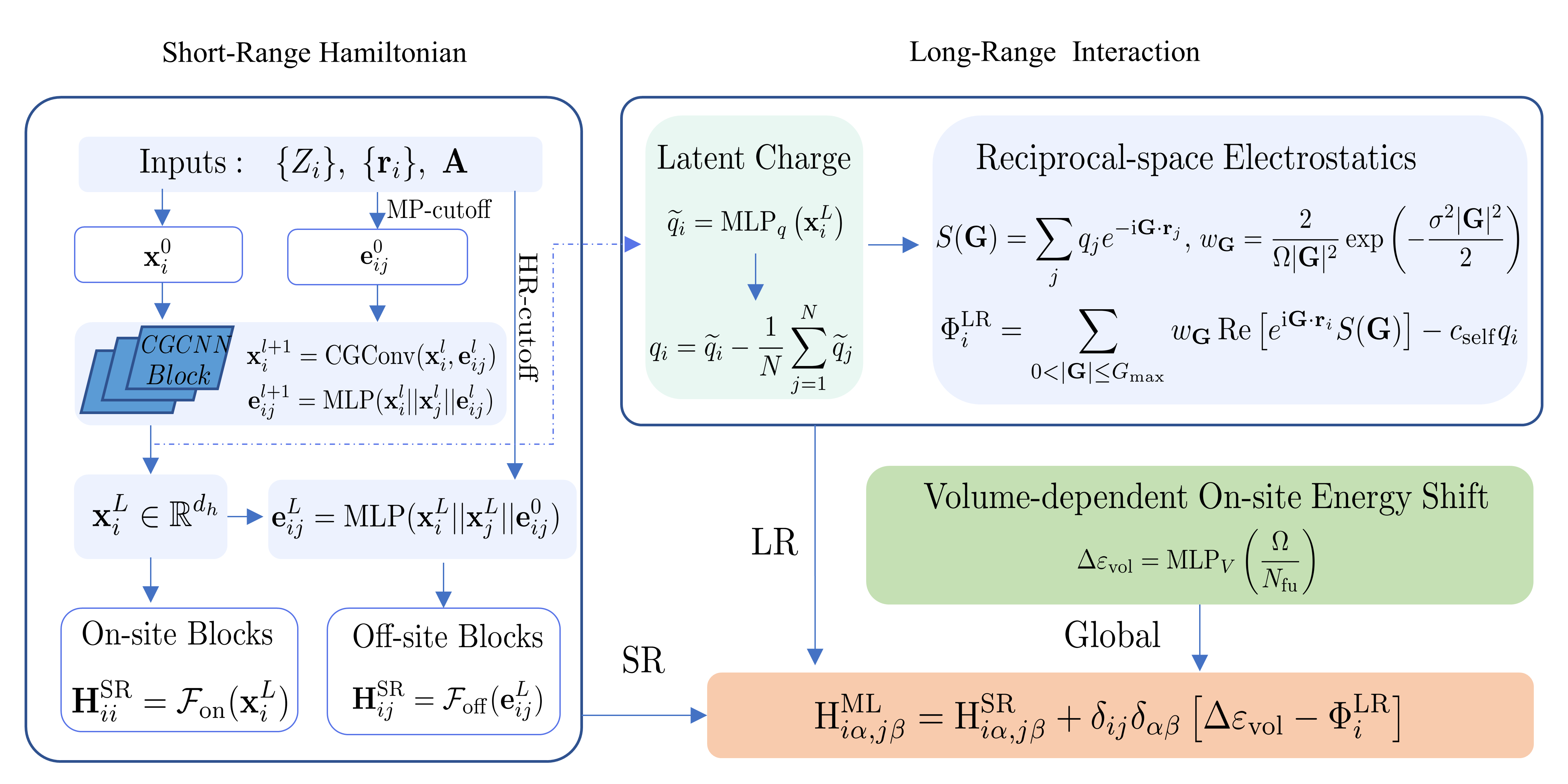}
    \caption{
Architecture of the MLWH, consisting of a CGCNN-based
short-range prediction branch, a latent-charge-based
long-range electrostatic branch, and a volume-dependent
global onsite-energy shift.
The three contributions are jointly learned to construct
the full Wannier Hamiltonian.
The MP and HR cutoffs define the distance limits for
message passing and offsite Hamiltonian block prediction,
respectively.
The symbols are defined as follows:
$N$, number of atoms;
$d_h$, hidden feature dimension;
$L$, number of message-passing layers;
$\Omega$, supercell volume;
$N_{\mathrm{fu}}$, number of formula units;
$\sigma$, Gaussian smoothing width;
$c_{\mathrm{self}}$, self-potential coefficient;
$\Vert$, feature concatenation.
}
    \label{fig:hamiltonian_architecture}
\end{figure}

MAPbI$_3$ is a dynamically disordered semiconductor
characterized by a soft inorganic lattice~\cite{Sendner2016OpticalPhonons}
and orientationally mobile organic cations~\cite{Bakulin2015CationReorientation}.
Even at room temperature, thermal fluctuations can induce
strong distortions of the Pb--I framework and molecular
reorientations~\cite{Frost2014Perovskite,Abramovitch2021DynamicDisorder}.
On one hand, these distortions can create local potential
extrema where band-edge states may localize.
On the other hand, distant distortions can also modulate
the local potential owing to the long-range nature of
Coulomb interactions~\cite{MaWang2015}.
These properties make it particularly challenging to
accurately predict the electronic Hamiltonian and the
corresponding electronic structure and optical properties.
Using the finite-temperature atomic configurations, we constructed
an MLWH model in a localized Wannier basis to describe the
electronic structure near the band gap.
Each MAPbI$_3$ formula unit is represented by 13 Wannier
orbitals derived from Pb $\mathrm{6s}$ and $\mathrm{6p}$ orbitals and I 5p orbitals.
The molecular orbitals of the organic cations lie far in energy
from the band edges and are therefore not explicitly included
in the Wannier basis.
As shown in Fig.~\ref{fig:hamiltonian_architecture},
the model comprises three components: a short-range
Hamiltonian, a long-range electrostatic contribution,
and a global volume-dependent shift.
The short-range branch employs a CGConv-based GNN~\cite{Xie2018CGCNN}, representing the periodic crystal using nodes for atoms and edges for atom--atom interactions. The inputs consist of atomic numbers ($Z_i$),
atomic positions ($\mathbf{r}_i$), and the lattice
matrix ($\mathbf{A}$).
Node features are initialized from atomic numbers,
while edge features are constructed from interatomic
distances ($r_{ij}$) and unit displacement vectors
($\hat{\mathbf{r}}_{ij}$).
After multiple message-passing layers, separate heads
predict onsite and hopping Hamiltonian matrix elements
from final node features ($\mathbf{x}_i^L$) and atom-pair
features ($\mathbf{e}_{ij}^L$), respectively. All atoms including small molecules contribute to the structural representation, whereas the Hamiltonian is constructed only in the Pb- and I-centered Wannier subspace. This branch captures variations in Hamiltonian matrix elements associated with relative atomic positions, structural distortions, and orbital hybridization. Here, it is noted that the present network does not explicitly enforce full rotational equivariance. Instead, we augment the training set through Cartesian axis permutations and sign changes to promote equivariance under these discrete transformations for the purpose of fast inference (see \hyperref[sec:methods_symmetry]{Methods}).

Although Wannier orbitals are spatially localized, their onsite energies can depend on electrostatic contributions beyond the local neighbor cutoff. We therefore introduce a long-range branch inspired by Latent Ewald Summation (LES)~\cite{Cheng2025LES}. A separate multilayer perceptron network predicts latent charges from the learned atomic features $\mathbf{x}_i^{(L)}$, followed by charge neutralization within each periodic supercell:
\begin{equation}
\widetilde q_i=F_q\!\left(\mathbf{x}_i^{(L)}\right),\qquad
q_i=\widetilde q_i-\frac{1}{N}\sum_{j=1}^{N}\widetilde q_j,
\label{eq:latent_charge}
\end{equation}
where $N$ is the number of atoms in the supercell. These latent charges act as learned effective long-range sources rather than prescribed formal ionic charges.
The long-range electrostatic potential at atomic site $i$
is evaluated using a reciprocal-space Ewald-type sum
with the analytical self-potential subtracted:
\begin{equation}
    \begin{aligned}
        \Phi_i^{\mathrm{LR}}
        &=
        \sum_{0<|\mathbf{G}|\leq G_{\max}}
        \frac{2}{\Omega|\mathbf{G}|^2}
        \exp\left(-\frac{\sigma^2|\mathbf{G}|^2}{2}\right)
        \operatorname{Re}
        \left[
            S(\mathbf{G})
            e^{i\mathbf{G}\cdot\mathbf{r}_i}
        \right]
        -\frac{2q_i}{\sigma(2\pi)^{3/2}},
    \end{aligned}
    \label{eq:lr_potential}
\end{equation}
where $\mathbf{G}$ denotes a reciprocal lattice vector,
$S(\mathbf{G})=\sum_j q_j e^{-i\mathbf{G}\cdot\mathbf{r}_j}$
is the latent-charge structure factor, $\mathbf{r}_i$ is the
atomic position, $\Omega$ is the supercell volume, $\sigma$
is the Gaussian smoothing width, and $G_{\max}$ is the
reciprocal-space cutoff. The last term represents the
analytical self-potential of the Gaussian-smoothed source.
The electrostatic normalization is absorbed into the learnable latent charges, which can also implicitly capture dielectric screening effects.
The Gaussian smoothing and reciprocal-space cutoff are
employed to reduce short-wavelength contributions to
the electrostatic potential. We therefore adopt a zeroth-order approximation and restrict the long-range contribution to diagonal onsite elements of the Hamiltonian. Higher-order contributions, including those to hopping elements, are not explicitly included in the present model. An independent volume-dependent branch predicts a common energy
shift $\Delta\varepsilon_{\mathrm{vol}}$ for all Wannier orbitals
from the volume per formula unit.
Unlike the spatially varying $\Phi_i^{\mathrm{LR}}$,
the volume-dependent term is a uniform shift within each
configuration and thus does not change its band gap or eigenfunctions. Therefore, the full Hamiltonian is
\begin{equation}
{\mathrm{H}_{i\alpha,j\beta}^{\mathrm{ML}}=\mathrm{H}_{i\alpha,j\beta}^{\mathrm{SR}}+\delta_{ij}\delta_{\alpha\beta}
\left[\Delta\varepsilon_{\mathrm{vol}}-\Phi_i^{\mathrm{LR}}
\right]}
    \label{eq:full_hamiltonian}
\end{equation}
where $i$ and $j$ are atomic indices, and $\alpha$
and $\beta$ are Wannier orbital indices on the
respective atoms. Here, $H^{\mathrm{SR}}$ denotes the short-range
Hamiltonian contribution of the full model. The negative sign in front of $\Phi_i^{\mathrm{LR}}$ follows from the negative charge of the electron, with the elementary charge magnitude absorbed into the latent-charge normalization. Section~\ref{sec:si_hamiltonian_training} gives the training datasets and network settings, and Section~\ref{sec:si_lr_hamiltonian} details the electrostatic kernel.

\begin{figure}[htbp]
    \centering
    \includegraphics[width=\linewidth]
    {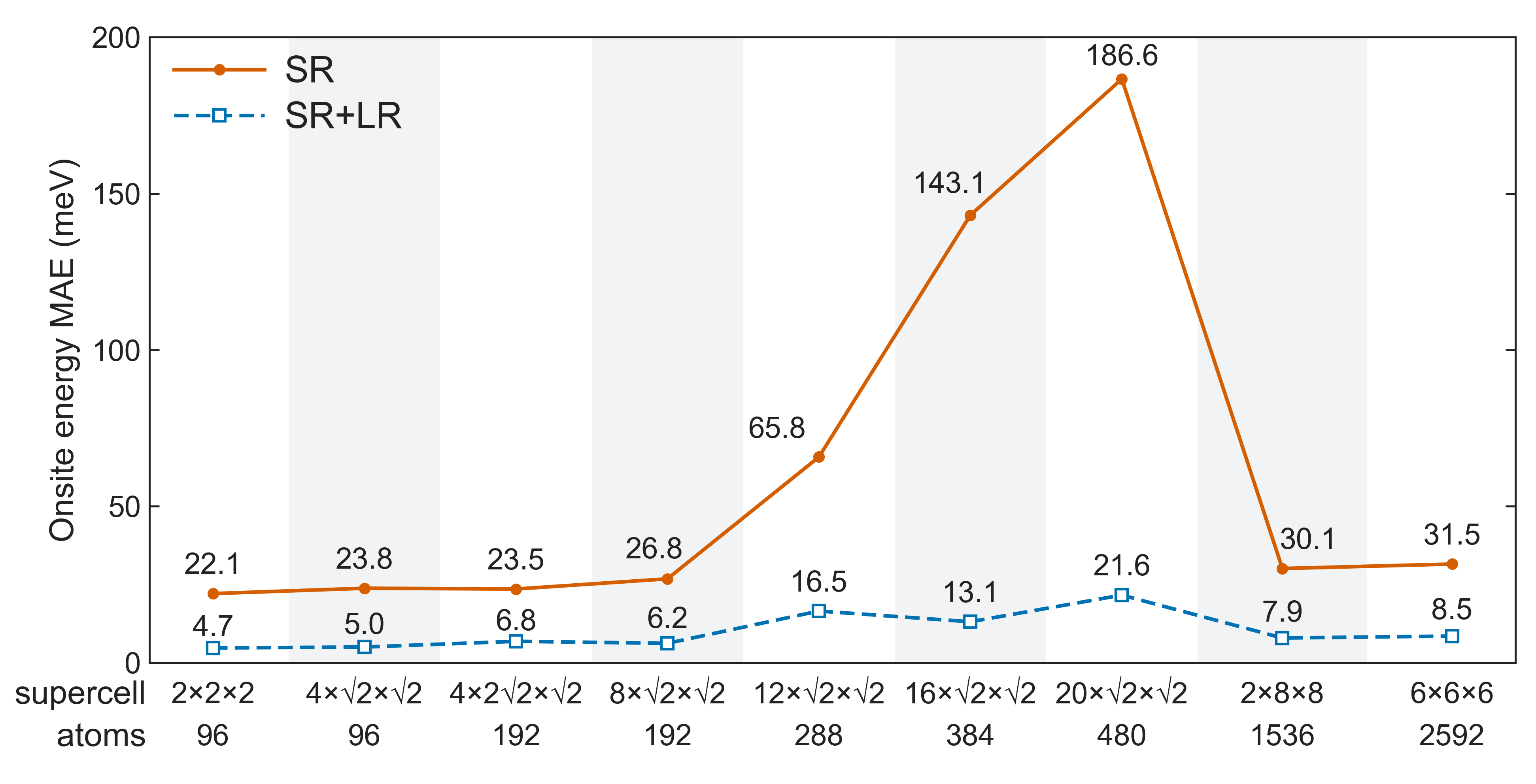}
\caption{
Prediction errors of diagonal onsite Hamiltonian
matrix elements for supercells of different sizes
and geometries.
Mean absolute errors (MAEs) of the SR and SR+LR
models are evaluated against matrix elements from
DFT--Wannier calculations for independent test
configurations.}
    \label{fig:onsite_mae}
\end{figure}

The accuracy of the Hamiltonian must be tested carefully before its application to large-scale calculations. We evaluated the prediction accuracy of Hamiltonian matrix
elements on independent test configurations using two models
trained on the same dataset, with (SR+LR model) and without
(SR model) the explicit long-range contribution. In both cases, the global volume-dependent energy shift is included in the model.
As shown in Fig.~\ref{fig:onsite_mae}, the errors in the
diagonal onsite matrix elements of the SR model are sensitive
to supercell size and shape, whereas the long-range contribution
substantially reduces these errors.
More importantly, for elongated supercells, such as
$16\times\sqrt{2}\times\sqrt{2}$ and longer supercells with
the same transverse dimensions, whose sizes are much larger
than those in the training structures (the training dataset
consists primarily of 192-atom supercells, as shown in
Table~\ref{tab:si_hamiltonian_training}), the onsite mean
absolute error (MAE) is reduced by approximately one order
of magnitude. Interestingly, the onsite MAE of the SR model decreases again
for the even larger $2\times8\times8$ and $6\times6\times6$
supercells. We speculate that the long-range electrostatic effects are
particularly pronounced in such elongated supercells because
the dipoles collectively behave like a parallel-plate capacitor. A comprehensive comparison of prediction errors is provided
in Supplementary Information (SI) Table~\ref{tab:si_hamiltonian_transfer}.
The hopping MAEs range from 2.48 to 2.78~meV for SR
and from 2.16 to 2.41~meV for SR+LR across all tested
supercells, indicating accurate learning of local
orbital couplings in both models. Although the explicit long-range contribution
is applied exclusively to diagonal onsite elements,
the SR+LR model also yields lower hopping MAEs.
This may be attributed to improved optimization of the
shared network parameters when the long-range contributions
to onsite elements are explicitly accounted for. A small matrix-element MAE does not necessarily guarantee accurate band structures and band gaps. Averaging over a large number of matrix elements may
obscure errors in those relevant to the band-edge states. We therefore also report the prediction errors of band energies and band gaps in Table~\ref{tab:si_hamiltonian_transfer}. The band-gap prediction errors of the SR model exhibit a clear dependence on supercell size and shape, with particularly large deviations in both elongated and large supercells. Incorporating the long-range contribution substantially reduces these errors.
Figs.~\ref{fig:si_hamiltonian_bands_12sqrt2} and~\ref{fig:si_hamiltonian_bands_6x6x6}
compare the band structures predicted by the SR and SR+LR models with
the DFT--Wannier results for the $12\times\sqrt{2}\times\sqrt{2}$
and $6\times6\times6$ supercells, respectively. The SR model exhibits apparent deviations in several valence and conduction bands, particularly near the band gap. By adding long-range interaction, the SR+LR model provides substantially better agreement with the DFT results. Of course, we notice there are still deviations to DFT. For the two representative configurations shown, the maximum absolute deviation is approximately 68 meV for the twenty bands closest to the band gap. These deviations may be further reduced by using more training data and a more complex network.

\subsection{Machine-learned interatomic potential and molecular dynamics}

To enable large-scale electronic-structure simulations
at finite temperatures, we trained an MLIP for MAPbI$_3$
to perform molecular dynamics (MD) simulations of
systems containing over one million atoms. We employed the MACE--LES MLIP~\cite{Batatia2022MACE,Cheng2025LES}, which combines local
many-body interactions described by an equivariant MACE
network with periodic long-range electrostatics.
In the first training stage, a preliminary potential was
trained using ab initio molecular dynamics (AIMD)
configurations from a $\sqrt{2}\times\sqrt{2}\times2$
(48-atom) supercell.
The dataset was then expanded through MLMD sampling of
$8\times\sqrt{2}\times\sqrt{2}$ (192-atom) supercells
at different temperatures and volumes, followed by DFT
calculations for representative configurations to refine
the model.

\begin{figure}[htbp]
    \centering
    \includegraphics[width=\linewidth]
    {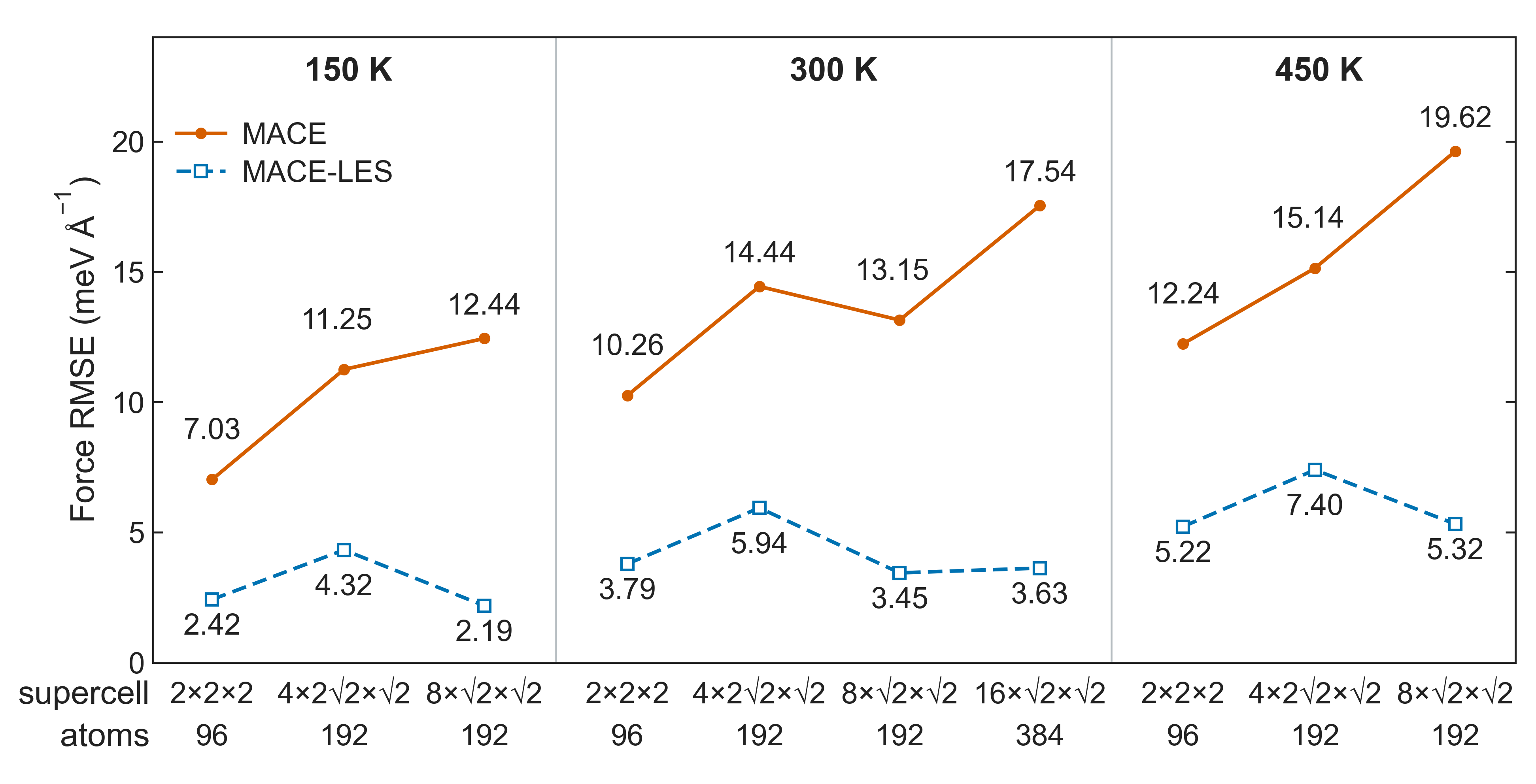}
    \caption{Force prediction errors of the MACE and MACE-LES
    models for supercells of different sizes and
    geometries at 150, 300, and 450~K.
    Root-mean-square errors (RMSEs) are evaluated
    against forces from DFT calculations for independent
    test configurations.}
    \label{fig:force_rmse}
\end{figure}

We evaluated the accuracy and transferability of MACE--LES
by comparing it with a MACE model without the long-range component.
As shown in Fig.~\ref{fig:force_rmse}, MACE--LES consistently
achieves lower force root-mean-square errors (RMSEs)
across all tested supercells with different sizes and
shapes at 150, 300, and 450~K.
Complete energy, force, and stress errors are provided
in Table~\ref{tab:si_mlff_errors}.
Notably, the improvement in force prediction accuracy
upon incorporating long-range electrostatics is less
pronounced than that observed for the Hamiltonian onsite
energy (Fig.~\ref{fig:onsite_mae}).
We speculate that this difference arises in part from
the spatial smoothness of the long-range potential,
which can substantially shift onsite energies while
producing relatively small spatial gradients.
Beyond force accuracy, MACE--LES reproduces the radial
distribution functions (RDFs) obtained from AIMD at 300~K
(Fig.~\ref{fig:si_rdf}).
Moreover, the phonon density of states calculated using
the trained MACE--LES model shows excellent agreement
with the DFT results (Fig.~\ref{fig:si_phonon_dos}).
These results demonstrate the ability of MLIP to
capture local structural statistics and dominant vibrational
characteristics for subsequent
finite-temperature large-scale MD simulations.

\subsection{A multiscale framework for electronic-structure calculations}

We applied the MLIP and MLWH to investigate band-edge
properties in a million-atom MAPbI$_3$ supercell at
a finite temperature.
Here, we consider a $48\times48\times48$ supercell containing
approximately 1.3 million atoms and spanning over
30~nm. However, for such a large system the MLIP calculation and
Hamiltonian prediction are not trivial numerically.
To reduce GPU memory requirements, the system is spatially
decomposed into smaller subdomains that can be processed independently. Each subdomain consists of a core region and an overlapping
buffer region.
Moreover, to accelerate the Ewald summation in both
MACE-LES and Hamiltonian prediction, we implemented
the particle-mesh Ewald (PME) method~\cite{Darden1993PME}, which exploits
the computational efficiency of fast Fourier transforms
(FFTs) (see \hyperref[sec:methods_pme]{Methods}).
For this supercell, we can perform one MD step and infer the corresponding
Hamiltonian within one minute. During the 4~ps NVT simulation at 300~K, the system becomes equilibrated over the final 2~ps, which is the interval sampled for band-gap calculations
(Fig.~\ref{fig:si_48_energy}). Fig.~\ref{fig:si_48_section}
shows a section through the final atomic configuration.

\begin{figure}[htbp]
    \centering
    \includegraphics[width=\linewidth]
    {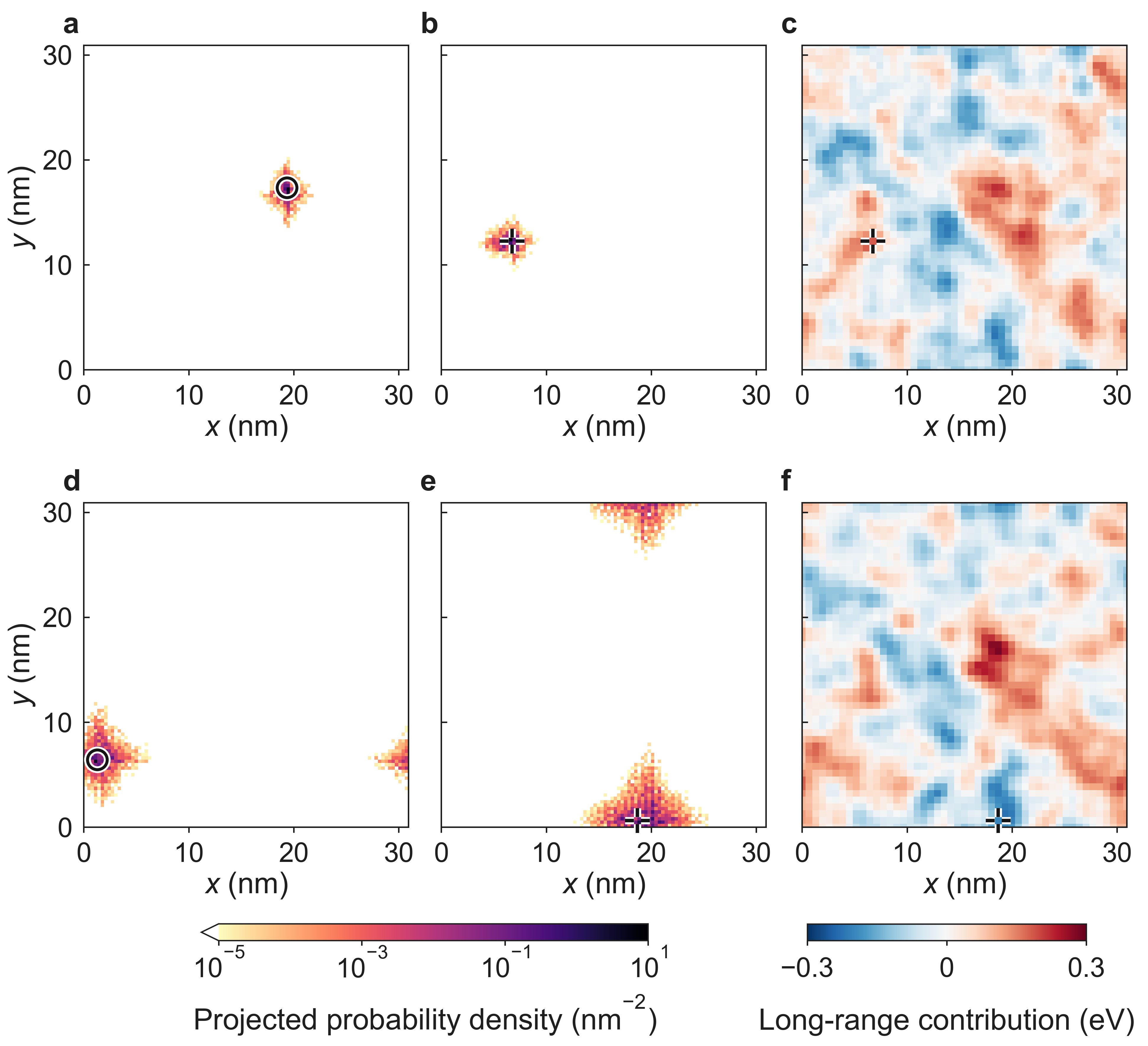}
\caption{
Spatial distributions of band-edge states and long-range
onsite energy shifts in MAPbI$_3$.
All calculations were performed without SOC for the same
MD snapshot of a $48\times48\times48$ supercell at 300~K.
The top and bottom rows correspond to the VBM and CBM,
respectively.
The first two columns show the probability densities
projected onto the $xy$ plane for the SR (\textbf{a,d})
and SR+LR (\textbf{b,e}) models.
Circles (SR) and crosses (SR+LR) mark the atomic sites
with the largest probability weights.
The third column shows the long-range onsite energy
shifts in the $xy$ planes passing through the sites
of maximum VBM weight (\textbf{c}) and maximum CBM
weight (\textbf{f}) in the SR+LR model.
}
\label{fig:bandedge_spatial}
\end{figure}

To understand the influence of incorporating long-range electrostatics on electronic states, we diagonalized the Hamiltonian for band-edge states and compared the spatial
distributions of the valence-band maximum (VBM) and
conduction-band minimum (CBM) predicted by SR and SR+LR
for identical atomic configurations taken from the MD
trajectory. As shown in Fig.~\ref{fig:bandedge_spatial}(a,b,d,e), both models yield localized
VBM and CBM states in the absence of spin-orbit coupling (SOC), consistent
with previous studies~\cite{Li2018Relaxation,MaWang2015}.
Despite this common localization behavior, the two
models predict substantially different spatial
distributions of both band-edge states in the
representative configuration.
For the SR+LR model, the largest VBM and CBM weights
occur at sites where the onsite energies, including
the long-range contribution ($-\Phi_i^{\mathrm{LR}}$),
are close to their maximum and minimum values,
respectively (SI Fig.~\ref{fig:si_onsite_comparison}(b,e)).
The range of the long-range contribution exceeds
25\% of that of the short-range part of the onsite
energies at Pb sites within the SR+LR model
(SI Fig.~\ref{fig:si_onsite_comparison}(d,f)).
These observations highlight the integrated influence
of local atomic environments and the atomic distortions far away. Similar features are observed in other MD snapshots. Based on the origin of long-range electrostatic interactions,
we expect the variations of the long-range
potential to be more pronounced at higher temperatures
or in larger supercells, which is further demonstrated in Fig.~\ref{fig:si_lr_fluctuation}.

\begin{figure}[htbp]
    \centering
    \includegraphics[width=\linewidth]
    {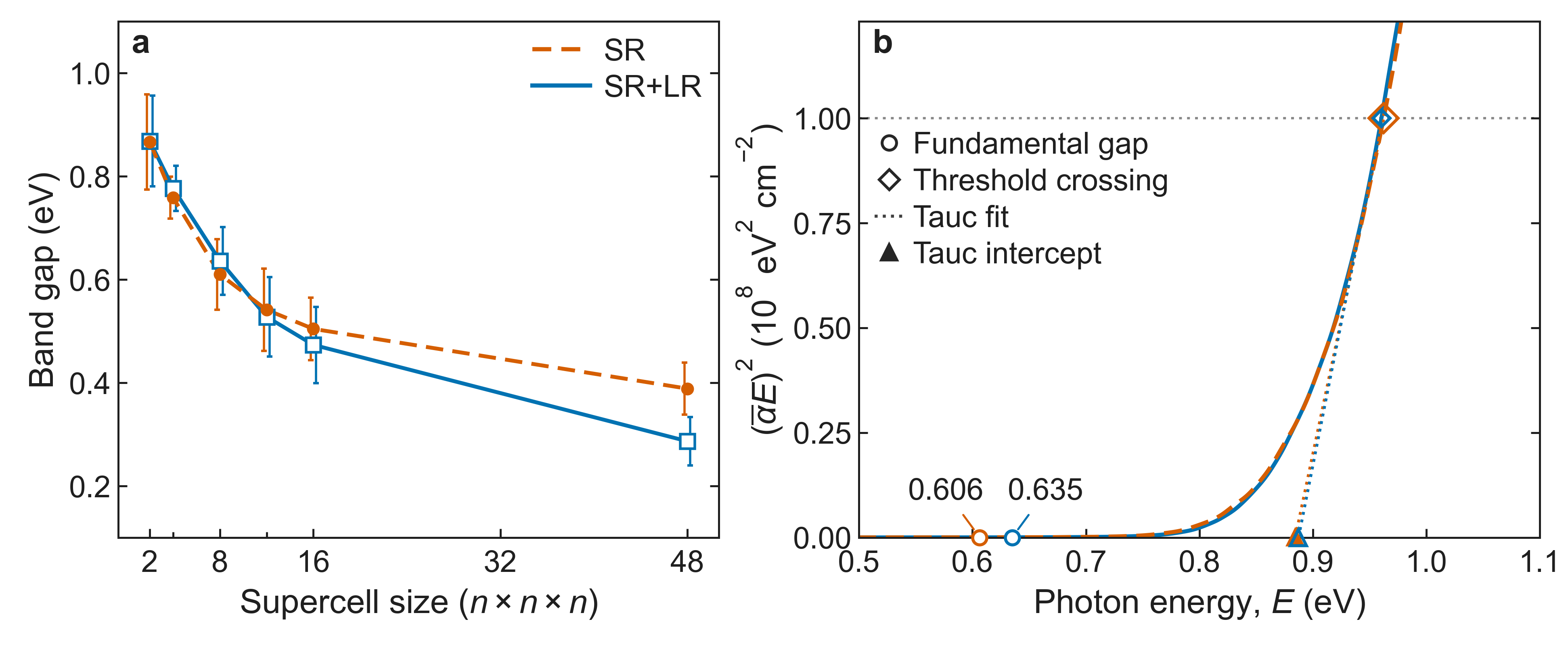}
    \caption{
    Effect of long-range electrostatics on band gaps
    and absorption edges.
    (\textbf{a}) Mean band gaps as a function of
    supercell size for the SR and SR+LR models.
    Error bars indicate standard deviations across
    sampled configurations.
    (\textbf{b}) Tauc spectra for the
    $8\times8\times8$ supercell.
    Circles, diamonds, and triangles denote mean
    fundamental gaps, threshold crossings, and
    local Tauc intercepts, respectively.
    Colored dotted lines indicate linear fits
    extrapolated to $(\bar{\alpha}E)^2=0$.
    All results are obtained at 300~K with SOC.}
    \label{fig:optical_lr}
\end{figure}

Next, we incorporate SOC into our large-scale Hamiltonian.
SOC associated with heavy Pb and I atoms plays an important
role in the electronic structure~\cite{BoyerRichard2016}, defect
properties~\cite{Du2015}, and carrier dynamics and
lifetimes~\cite{Zheng2015,Zheng2018} of MAPbI$_3$.
Within the localized Wannier representation, SOC is
introduced through atomic onsite coupling terms of the
form $\lambda_i\mathbf{L}_i\cdot\mathbf{S}_i$ for the
$p$ orbitals of Pb and I. This approximation is motivated by the predominantly
atomic character of SOC~\cite{Cuadrado2021} and has
been widely adopted in tight-binding models of halide
perovskites~\cite{Kim2014,Zheng2015,BoyerRichard2016}.
The effective SOC coupling strengths $\lambda_i$ are
obtained by fitting the onsite SOC matrix elements of
the DFT--Wannier Hamiltonians (see \hyperref[sec:methods_soc]{Methods}).
Fig.~\ref{fig:si_soc_lambda} compares the ML-predicted coupling
strengths with the DFT-fitted values.
Adding onsite SOC with the
DFT-fitted coefficients to the scalar Hamiltonian reproduces the main
features of the fully relativistic DFT dispersion near the band
edges (Fig.~\ref{fig:si_soc_bands}).
By including SOC in both the SR and SR+LR models,
we diagonalize the Hamiltonians and compute the band
gaps over MD trajectories for different supercell sizes
ranging from $2\times2\times2$ to $48\times48\times48$
(Fig.~\ref{fig:optical_lr}(a)). First, including SOC markedly reduces the band gaps predicted
by both models compared with the results without SOC
(Fig.~\ref{fig:si_gap_without_soc}). The SR+LR model tends to yield smaller band gaps for larger supercells compared with the SR model.
Similar size-dependent behavior is observed in the
absence of SOC.

With SOC included, the VBM remains localized, whereas
the CBM exhibits a more spatially extended distribution
in both models compared with the results without SOC
(Fig.~\ref{fig:si_neff}(b)).
This is consistent with previous observations that
conduction-band-edge states are more robust against
thermal structural fluctuations than valence-band-edge
states~\cite{Zheng2018}.
This behavior is attributed to the onsite SOC of
$p$ orbitals, which mixes $\mathrm{p}_{\mathrm{x}}$,
$\mathrm{p}_{\mathrm{y}}$, and $\mathrm{p}_{\mathrm{z}}$
orbitals with different spin components and may enhance
effective interorbital hopping. Despite this common behavior, the spatial distribution
of the CBM differs between the SR and SR+LR models (Fig.~\ref{fig:si_bandedge_maps}(g,h)). In the SR+LR model, the CBM probability density is
concentrated in regions with large negative long-range
onsite-energy shifts.

We further calculated the optical absorption spectra of
MAPbI$_3$ at 300~K for supercells up to $8\times8\times8$, using the single-particle eigenenergies
and eigenfunctions obtained from our MLWH, together with
the position-operator matrix elements (see \hyperref[sec:methods_optical]{Methods}).
The latter are predicted using the same network
architecture as the MLWH model. Fig.~\ref{fig:si_position_operator}
compares the predicted matrix elements with their DFT--Wannier values.
As shown in Fig.~\ref{fig:optical_lr}(b), for identical
$8\times8\times8$ supercell configurations, the average
electronic band gaps predicted by the SR and SR+LR
models are 0.606 and 0.635~eV, respectively, whereas
their near-edge absorption spectra and Tauc-extrapolated
intercepts are nearly identical.
Similar behavior is observed in the size dependence
of the absorption spectra (Fig.~\ref{fig:si_optical_size}).
This distinction arises because the electronic band gap
is determined by the band-edge energy difference, whereas
optical absorption depends on the eigenenergies and the
corresponding optical transition matrix elements. Changes in band-edge energies and their spatial
distributions do not necessarily lead to strong
optical transitions. Transitions involving localized states near the band
gap may have small oscillator strengths and thus
contribute primarily to the absorption tail.
Consequently, the main absorption edge and the
Tauc-extrapolated intercept show better agreement
between the two models and a weaker dependence
on supercell size than the electronic band gap. A similar disparity between the changes in the
electronic band gap and the optical absorption edge
has been reported for MAPbI$_3$ containing charged
domain walls~\cite{Chen2018}.

\section{Discussion}
\label{sec:discussion}

While local GNNs can accurately capture orbital hybridization
and short-range couplings, long-range electrostatic
interactions can introduce substantial onsite-energy
variations in dynamically disordered bulk systems
even when the total polarization averages to zero.
Our framework combines local Hamiltonian learning and
long-range electrostatic interactions based on latent
charges, thereby significantly improving onsite-energy,
band-structure, and band-gap predictions across the
tested anisotropic and three-dimensionally expanded
supercells. Here, we also note that the nonuniqueness of the Wannier representation poses a challenge for Hamiltonian
learning~\cite{Marzari2012Wannier,Souza2001}.
We mitigate this issue by employing consistent
atomic-orbital projections and disentanglement without
subsequent maximal localization.
Conventional maximal localization does not necessarily
preserve orbital symmetry~\cite{Sakuma2013}.
In the present work, our network is designed without
explicit rotational equivariance, relying instead on
data augmentation through coordinate-axis permutations.
This design avoids higher-order tensor products
and enables accurate and efficient large-scale
Hamiltonian predictions with a relatively simple
network architecture. Together with spatial domain decomposition and PME
acceleration, our framework enables MD simulations and
Hamiltonian predictions for systems containing over
one million atoms.

\section{Acknowledgments}

\label{sec:Acknowledgments}

This work was supported by the National Natural Science Foundation of China (Grant No. 62305215) and the Shanghai Committee of Science and Technology (Grant No. 25JC3200500). Computational resources were provided by the HPC platform of ShanghaiTech University.

\section{Methods}

\subsection{DFT calculations and training database}

All DFT calculations were performed using Quantum
ESPRESSO~\cite{Giannozzi2009} with the
Perdew--Burke--Ernzerhof (PBE) exchange--correlation
functional~\cite{Perdew1996} and D3 van der Waals
corrections~\cite{Grimme2010}.
Scalar-relativistic norm-conserving pseudopotentials
from the ONCV-PWM-PBE library were employed for
calculations without SOC~\cite{Hamann2013}.
The initial atomic structure was taken from the
experimentally determined tetragonal phase of MAPbI$_3$
at 295~K~\cite{Ren2016}.
The lattice parameters and atomic positions were fully
relaxed.
Initial training configurations for the interatomic
potential were generated from NPT AIMD simulations of a
$\sqrt{2}\times\sqrt{2}\times2$ (48-atom) supercell
at different temperatures.
The dataset was subsequently expanded through MLMD
sampling of an $8\times\sqrt{2}\times\sqrt{2}$
(192-atom) supercell at temperatures ranging from
100 to 450~K and external pressures of
$-0.5$, 0, and 0.5~GPa.
Among the sampled configurations, 1,200 structures
were selected. Their total energies, atomic forces,
and stresses were calculated using wavefunction and
charge-density cutoffs of 100 and 400~Ry, respectively,
for final fine-tuning of the interatomic potential.

Electronic Hamiltonians were constructed from
MLMD-generated atomic configurations using DFT and
Wannier90~\cite{Pizzi2020}.
The Wannier basis comprised orbitals derived from
Pb $\mathrm{6s}$ and $\mathrm{6p}$ orbitals and I $\mathrm{5p}$ orbitals,
yielding 13 Wannier orbitals per MAPbI$_3$ formula unit.
For entangled bands, a fixed-dimensional Wannier
subspace was obtained through band disentanglement~%
\cite{Souza2001}.
To reduce orbital mixing and gauge variations across
thermally disordered configurations, the Wannier
functions were constructed from atomic-orbital
projections without subsequent spread minimization.
The resulting real-space Hamiltonian matrix elements,
$\mathbf{H}_{mn}(\mathbf{R})$, and position-operator matrix
elements, $\mathbf{r}_{mn}(\mathbf{R})$, were used
to train the corresponding machine-learning models.
Wavefunction and charge-density cutoffs of 50 and
200~Ry, respectively, were used for constructing
the Wannier matrices.
Detailed DFT settings, Wannier energy windows,
disentanglement parameters, and matrix construction
procedures are provided in Section~\ref{sec:si_reference_labels}.

\subsection{Machine-learned interatomic potential (MLIP)}

We employed MACE--LES~\cite{Batatia2022MACE,Cheng2025LES}
to construct an MLIP combining local many-body
interactions with periodic long-range electrostatics.
The model consists of two MACE interaction blocks
with a local cutoff radius of 5.5~\AA.
Long-range electrostatic interactions are described
using LES with environment-dependent effective
monopoles, dipoles, and quadrupoles predicted by
the neural network~\cite{Park2026Multipoles}.
The Gaussian width and the length parameter defining
the reciprocal-space cutoff ($G_{\max}=2\pi/d_l$)
were set to $\sigma=4$~\AA{} and $d_l=5$~\AA,
respectively.

The MACE--LES potential was initially trained from
scratch, using DFT data calculated at a wavefunction
cutoff of 50~Ry by jointly fitting total energies,
atomic forces, and stresses.
The model was subsequently fine-tuned using the
100~Ry DFT data described above
(Table~\ref{tab:si_potential_training}).
The resulting MACE--LES potential was used for
finite-temperature MD simulations and the generation
of atomic configurations for subsequent
electronic-structure calculations.

\subsection{Machine-learned Wannier Hamiltonian (MLWH)}

The Hamiltonian model employs a six-layer CGConv
network~\cite{Xie2018CGCNN}
with a local cutoff radius of 6~\AA{} and
64-dimensional features for both nodes and edges.
Interatomic geometries are encoded using radial basis
functions and real spherical harmonics up to angular
order $l=3$.
Separate prediction heads generate onsite and interatomic
matrix elements of the Hamiltonian and position operator.
Interatomic matrix elements are predicted for atom pairs
within a cutoff distance of 13~\AA.
All atoms contribute to local environment encoding,
whereas the matrix elements are predicted only for
Wannier orbitals associated with Pb and I atoms.

The long-range electrostatic branch uses a Gaussian
width of $\sigma=4$~\AA{} and a length parameter
of $d_l=12$~\AA{} defining the reciprocal-space
cutoff ($G_{\max}=2\pi/d_l$).
The latent charges are centered within each periodic
configuration to ensure charge neutrality.
The global volume-dependent branch takes the volume
per formula unit as input and is included in both
the SR and SR+LR models.
Each model is optimized against the same set of
DFT--Wannier Hamiltonian and position-operator
matrices using the loss function
\begin{equation}
    \mathcal{L}
    =
    \mathcal{L}_{H,\mathrm{on}}
    +\mathcal{L}_{H,\mathrm{off}}
    +\mathcal{L}_{r,\mathrm{on}}
    +\mathcal{L}_{r,\mathrm{off}}
    +\mathcal{L}_{\mathrm{Herm}},
    \label{eq:mlwh_loss}
\end{equation}
where the first four terms are weighted mean-square
errors over valid matrix elements, with greater weight
assigned to diagonal onsite Hamiltonian elements.
The last term penalizes deviations from Hermiticity
in the predicted Hamiltonian.
Model optimization involved staged training and
fine-tuning, with symmetry-based data augmentation
applied in the final training stage
(Section~\ref{sec:si_hamiltonian_training}).
The final model was selected based on the validation
loss.

\subsection{Symmetry-based data augmentation}
\label{sec:methods_symmetry}

To improve generalization across spatial orientations,
we employed symmetry-based data augmentation using
the transformation rules of the atomic-orbital
projected Wannier functions.
The Wannier basis consists of Pb $\mathrm{6s}$ and $\mathrm{6p}$ orbitals
and I $\mathrm{5p}$ orbitals, with $\mathrm{s}$ orbitals transforming
as scalars and real $\mathrm{p}$ orbitals as vectors.
Orthogonal transformations corresponding to permutations
and sign changes of the Cartesian axes therefore allow
the transformed Hamiltonian matrices to be constructed
directly.
We used all 48 orthogonal operations of the cubic
point group $O_h$, comprising 24 proper rotations
and their combinations with spatial inversion.
For each orthogonal transformation $Q$, atomic
coordinates, lattice vectors, and the corresponding
Wannier matrices were transformed consistently.
The Hamiltonian matrices were transformed according to
\begin{equation}
H'_{ij}(\mathbf{R}')
=
D_i(Q)H_{ij}(\mathbf{R})D_j^{\mathrm T}(Q),
\end{equation}
where $\mathbf{R}'=Q\mathbf{R}$ and $D_i(Q)$ denotes
the orbital transformation matrix for atom $i$.
The position-operator matrices were additionally
transformed with respect to their Cartesian vector
components.
All 48 operations were applied during the final
fine-tuning stage, while validation and test
configurations remained unaugmented.

\subsection{Spatial decomposition and particle-mesh
Ewald acceleration}
\label{sec:methods_pme}

To reduce the memory requirements of large-scale
calculations, we employed spatial decomposition for
local neural-network message passing.
For the MACE--LES potential, the periodic supercell
was partitioned into non-overlapping core regions,
each surrounded by a buffer region containing all
neighboring atoms required for complete message passing
across domain boundaries.
The extent of each buffer region was determined by
the local cutoff radius and the number of message-passing
layers.
An additional distance margin (neighbor-list skin)
of 1~\AA{} was introduced to accommodate atomic
displacements between neighbor-list updates during
molecular dynamics.
Short-range atomic energies and latent multipoles were
counted only once within their respective core regions,
whereas force contributions from overlapping domains
were accumulated for each atom.

Periodic long-range interactions were accelerated
using the particle-mesh Ewald (PME) method.
Environment-dependent latent multipoles were assigned
to a periodic mesh using B-spline interpolation~\cite{Essmann1995SPME},
followed by fast Fourier transforms (FFTs) to evaluate
the long-range electrostatic energy in reciprocal space.
To avoid storing a computational graph spanning
the entire local network and PME calculation,
force evaluation was performed in stages.
First, domain-wise MACE calculations produced the
short-range energies and latent multipoles.
PME then evaluated the long-range energy and its
derivatives with respect to atomic coordinates and
multipoles.
Finally, the local network was recomputed to propagate
the multipole gradients to atomic coordinates through
the chain rule, yielding the complete atomic forces.
Section~\ref{sec:si_scalable_implementation} reports the memory use,
timings, and force comparisons for domain decomposition and PME.

For large-scale electronic Hamiltonian calculations,
message passing was performed in edge batches,
with messages accumulated and normalized over the
entire supercell at each layer to preserve the
original network operations.
PME was also used to accelerate the long-range
Hamiltonian contribution.
Here, we use only the cell-neutralized latent
monopoles (i.e., latent charges) to evaluate
electrostatic potentials at Pb and I sites.
The resulting onsite-energy shifts were applied to diagonal
onsite elements of the Wannier Hamiltonian.

\subsection{Spin--orbit coupling (SOC)}
\label{sec:methods_soc}

SOC was incorporated into the predicted scalar
Wannier Hamiltonian through atom-resolved onsite
$\lambda_i\mathbf{L}\cdot\mathbf{S}$ terms~%
\cite{Apergi2023WannierSOC,Kim2014}.
The onsite $p$-orbital blocks of the spinor Wannier
Hamiltonian for Pb and I atoms were extracted from
fully relativistic DFT calculations.
After removing the spin-independent components,
the effective SOC coupling strengths $\lambda_i$ were
determined by least-squares fitting
(Eq.~\eqref{eq:si_soc_lambda_extraction}).
With the scalar Hamiltonian network backbone frozen,
an independent prediction head was trained to predict
$\lambda_i$ from the local atomic environment.
Fig.~\ref{fig:si_soc_lambda} compares the predicted
and DFT-fitted SOC coupling strengths for Pb and I.
The resulting spinor Hamiltonian is expressed as
\begin{equation}
    H^{\mathrm{SOC}}
    =
    H^{\mathrm{ML}}\otimes I_2
    +
    \sum_{i\in\mathrm{Pb,I}}
    \lambda_i(\mathbf{L}\cdot\mathbf{S})_i,
\end{equation}
where $I_2$ is the identity matrix in spin space,
and the local SOC terms act only on the corresponding
onsite $p$-orbital blocks.

\subsection{Optical absorption calculations}
\label{sec:methods_optical}

Optical absorption spectra of MAPbI$_3$ were calculated
within the independent-particle approximation using
the MLWH and position-operator matrices, with SOC
included.
Atomic configurations for the $2\times2\times2$,
$4\times4\times4$, and $8\times8\times8$ supercells
were sampled from NVT trajectories at 300~K.
Interband transition matrix elements were constructed
from the Wannier position-operator matrices and the
wave-vector derivatives of the Hamiltonian~\cite{Ibanez2022Optical}.
For each sampled configuration, we converted each diagonal component
of the complex dielectric tensor ($xx$, $yy$, and $zz$) to an absorption
coefficient. We then averaged these coefficients over directions and
configurations (Eq.~\eqref{eq:si_optical_alpha}).
A Lorentzian broadening with a half-width at
half-maximum of 10~meV was used.

To examine the influence of long-range electrostatics,
optical responses were calculated using the SR and
SR+LR Hamiltonians for identical $8\times8\times8$
supercell configurations.
For each atomic configuration, the SR and SR+LR
models used the same site-resolved SOC coefficients
and their respective predicted position-operator
matrices. Transition energies and optical transition
matrix elements were evaluated separately for each
Hamiltonian.
We used the direct-transition Tauc representation~\cite{Chen2018}
and compared the intercepts of local linear fits with the
fundamental electronic gaps on the same $k$ mesh.
Section~\ref{sec:si_optical_edge} provides the
optical-response equations, sampling details,
and the threshold and fitting window used for the Tauc extrapolation.

\FloatBarrier

\clearpage
\pdfbookmark[0]{Supplementary Information}{supplement}
\addtocontents{toc}{\protect\setcounter{tocdepth}{1}}
\setcounter{section}{0}
\setcounter{subsection}{0}
\setcounter{equation}{0}
\setcounter{figure}{0}
\setcounter{table}{0}
\renewcommand{\thesection}{S\arabic{section}}
\renewcommand{\thesubsection}{\thesection.\arabic{subsection}}
\renewcommand{\theequation}{S\arabic{equation}}
\renewcommand{\thefigure}{S\arabic{figure}}
\renewcommand{\thetable}{S\arabic{table}}
\renewcommand{\theHsection}{supp.\arabic{section}}
\renewcommand{\theHsubsection}{\theHsection.\arabic{subsection}}
\renewcommand{\theHequation}{supp.\arabic{equation}}
\renewcommand{\theHfigure}{supp.\arabic{figure}}
\renewcommand{\theHtable}{supp.\arabic{table}}

\begin{center}
  {\LARGE\bfseries Supplementary Information\par}
  \vspace{0.7em}
  {\large\bfseries Scalable Wannier Hamiltonian learning with long-range\\
electrostatics for dynamically disordered materials\par}
\end{center}
\tableofcontents
\bigskip
\noindent\hyperref[sec:references]{References for the main text and Supplementary Information}%
\nobreak\dotfill\nobreak\pageref{sec:references}
\clearpage

\FloatBarrier
\section{Plane-wave cutoff convergence and stress--energy consistency}
\label{sec:si_stress_convergence}

We examined the numerical consistency between DFT energies
and stresses using a 192-atom MAPbI$_3$ configuration.
With fractional atomic coordinates held fixed, the lattice
vectors were uniformly scaled by a factor of $1+\epsilon$,
where $\epsilon=-h,0,+h$ ($h=0.002$).
The hydrostatic pressure obtained from Quantum ESPRESSO
is given by
$P_{\mathrm{QE}}=\mathrm{Tr}(\boldsymbol{\sigma}_{\mathrm{QE}})/3$,
where $\boldsymbol{\sigma}_{\mathrm{QE}}$ denotes the stress
tensor under the compression-positive convention.
To assess the consistency between the calculated energy
and stress, we independently evaluated the pressure
using the relation $P=-\partial E/\partial V$.
For isotropic strain, $V(\epsilon)=V_0(1+\epsilon)^3$.
Using a central finite-difference approximation, we obtain
\begin{equation}
    P_{\mathrm{FD}}
    =
    -\frac{E(+h)-E(-h)}{6hV_0},
    \label{eq:si_fd_pressure}
\end{equation}
where $E(\pm h)$ are the total energies of the strained
configurations and $V_0$ is the unstrained cell volume.

\begin{table}[htbp]
    \centering
    \caption{Convergence of the hydrostatic pressures obtained
directly from Quantum ESPRESSO ($P_{\mathrm{QE}}$) and finite-difference
    hydrostatic pressures ($P_{\mathrm{FD}}$) with respect to the wavefunction
    cutoff.
    The absolute pressure discrepancy is defined as
    $|\Delta P|=|P_{\mathrm{QE}}-P_{\mathrm{FD}}|$.}
    \label{tab:si_cutoff_convergence}
    \begin{tabular}{rrrr}
        \toprule
        $E_{\mathrm{cut}}^{\mathrm{wfc}}$ (Ry)
        & $P_{\mathrm{QE}}$ (GPa)
        & $P_{\mathrm{FD}}$ (GPa)
        & $|\Delta P|$ (GPa) \\
        \midrule
        50  & -0.8252 & -0.5611 & 0.2641 \\
        60  & -0.6631 & -0.5732 & 0.0899 \\
        70  & -0.5945 & -0.5771 & 0.0174 \\
        80  & -0.5853 & -0.5785 & 0.0069 \\
        90  & -0.5818 & -0.5790 & 0.0028 \\
        100 & -0.5806 & -0.5792 & 0.0014 \\
        \bottomrule
    \end{tabular}
\end{table}

As shown in Table~\ref{tab:si_cutoff_convergence},
increasing the wavefunction cutoff from 50 to 100 Ry
reduced the pressure discrepancy from 0.2641 to
0.0014 GPa. These results indicate that a wavefunction
cutoff of 50 Ry is insufficient to ensure numerical
consistency between the calculated pressure and the
energy derivative. In a conservative neural network potential, forces and
stresses are obtained as derivatives of the same predicted
energy function. Inconsistencies between DFT energy--strain
derivatives and stresses can therefore impose competing
constraints during joint training, making it more difficult
to simultaneously minimize energy and stress errors.
Accordingly, the final MACE--LES potential was trained
using DFT energies, forces, and stresses calculated at
wavefunction and charge-density cutoffs of 100 and 400 Ry,
respectively.

\FloatBarrier
\section{Data generation and model training}

\subsection{DFT calculations and Wannier construction}
\label{sec:si_reference_labels}

DFT calculations were performed using Quantum ESPRESSO~\cite{Giannozzi2009}
with the PBE functional~\cite{Perdew1996}, D3 dispersion
corrections~\cite{Grimme2010}, and scalar-relativistic norm-conserving
pseudopotentials~\cite{Hamann2013} from the
\href{https://www.pwmat.com/potential-download}{PWmat ONCV-PWM-PBE library}.
The electronic convergence threshold was $10^{-10}$~Ry.
Wavefunction and charge-density cutoffs of $100/400$~Ry
were used to generate the training data for the final
interatomic potential, while $50/200$~Ry were used for
the Wannier Hamiltonian and position-operator matrices.
For these datasets, unshifted $k$-point meshes of
$1\times3\times3$ and $2\times2\times2$ were used for
the 192-atom and 384-atom supercells, respectively.

The Wannier orbitals were constructed using Wannier90~\cite{Pizzi2020}
with Pb $(s,p_\mathrm{z},p_\mathrm{x},p_\mathrm{y})$
and I $(p_\mathrm{z},p_\mathrm{x},p_\mathrm{y})$
orbitals as initial projections, yielding 13 Wannier
orbitals per MAPbI$_3$ formula unit.
For a supercell containing $N$ formula units, the lower
boundaries of the outer and frozen energy windows were
set to the midpoints between the $6N$th and $(6N+1)$th
Kohn--Sham levels and between the $11N$th and $(11N+1)$th
levels at $\Gamma$, respectively.
The upper boundaries were set to 5 and 1~eV above
the conduction-band minimum, respectively.
Band disentanglement~\cite{Souza2001} was performed without subsequent
localization iterations to maintain the projection-based
orbital character.

The Wannier Hamiltonians faithfully reproduce the DFT
eigenvalues within the frozen energy window, with mean absolute
errors below $10^{-5}$~eV for all validation configurations.
The Wannier centres remain close to their corresponding
atomic positions, with a maximum displacement of
approximately 0.37~\AA, facilitating the association of
Wannier matrix elements with atomic geometries.

\subsection{Interatomic potential datasets and training}
\label{sec:si_potential_training}

The interatomic potential was developed in three stages:
initial training, iterative training, and final fine-tuning.

In the initial training stage, a MACE potential~\cite{Batatia2022MACE}
was trained using configurations
sampled from ab initio molecular dynamics (AIMD) simulations
of a 48-atom MAPbI$_3$ supercell at 300, 350, 400, and
450~K under an external pressure of 1~atm.
The wavefunction and charge-density cutoffs were set to
80 and 320~Ry, respectively, with an unshifted
$3\times3\times2$ $k$-point mesh.

During iterative training, the dataset was progressively
expanded through machine-learning molecular dynamics (MLMD)
sampling and subsequent DFT calculations.
The sampling was extended to temperatures from 100 to
450~K in intervals of 50~K and pressures of $-0.5$, 0,
and 0.5~GPa.
A MACE--LES potential was developed using a dataset of
2,040 configurations of 192- and 384-atom supercells,
with wavefunction and charge-density cutoffs of 50 and
200~Ry, respectively.

For the final fine-tuning, 1,200 configurations of the
192-atom supercell were selected from the existing dataset
and recalculated at wavefunction and charge-density
cutoffs of 100 and 400~Ry, respectively, based on the
stress convergence test in
Section~\ref{sec:si_stress_convergence}.
The datasets and their partitions are summarized in
Table~\ref{tab:si_potential_training}.

\begin{table}[htbp]
\centering
\caption{DFT datasets and training--validation partitions
for the three stages of interatomic potential development.
Cutoffs refer to the wavefunction and charge density,
respectively.}
\label{tab:si_potential_training}
\small
\setlength{\tabcolsep}{4pt}
\begin{tabular}{lcccc}
\hline
Stage & Atoms & Cutoffs (Ry) & Train & Val. \\
\hline
Initial training
& 48 & 80/320 & 550 & 29 \\
Iterative training
& 192, 384 & 50/200 & 1938 & 102 \\
Final fine-tuning
& 192 & 100/400 & 1080 & 120 \\
\hline
\end{tabular}
\end{table}

The final MACE--LES potential~\cite{Cheng2025LES}
consisted of two interaction layers with a local
cutoff radius of 5.5~\AA.
The hidden irreducible representations were
$64\times0e+64\times1o$, with a correlation order of 3,
a maximum spherical harmonic degree of $l_{\max}=3$,
and eight radial basis functions.
Long-range electrostatic interactions were described
by learned atomic monopoles, dipoles, and quadrupoles~\cite{Park2026Multipoles},
with a Gaussian width of $\sigma=4$~\AA\ and a
reciprocal-space length parameter of $d_l=5$~\AA.

The model was optimized using a weighted mean-squared
error loss,
\begin{equation}
    \mathcal{L}
    =
    w_E\mathcal{L}_E
    +
    w_F\mathcal{L}_F
    +
    w_{\sigma}\mathcal{L}_{\sigma},
    \label{eq:si_potential_loss}
\end{equation}
where $\mathcal{L}_E$, $\mathcal{L}_F$, and
$\mathcal{L}_{\sigma}$ denote the mean-squared errors
of energies per atom, force components, and stress
tensor components, respectively.
The corresponding loss weights were set to 1, 100,
and 10,000.
The final fine-tuning was performed for 200 epochs
using the Adam optimizer with AMSGrad, an initial
learning rate of $10^{-3}$, a batch size of 4,
and a weight decay of $5\times10^{-7}$.
An exponential moving average with a decay factor
of 0.99 was employed.
The model with the lowest validation loss was selected
for subsequent MD simulations.
For comparison, a short-range MACE potential was obtained
by removing the LES branch and fine-tuning the local network using the same $100/400$~Ry dataset and
training settings.

\subsection{Wannier Hamiltonian datasets and training}
\label{sec:si_hamiltonian_training}

The training and validation datasets for the Wannier
Hamiltonian and position-operator matrices were constructed
from MLMD trajectories of $8\times\sqrt{2}\times\sqrt{2}$
and $4\times2\sqrt{2}\times2\sqrt{2}$ supercells containing
192 and 384 atoms, respectively.
Both supercells were sampled at temperatures from 100 to
450~K in intervals of 50~K and pressures of $-0.5$, 0,
and 0.5~GPa.
The configurations were divided into 1,367
training and 72 validation configurations, as summarized
in Table~\ref{tab:si_hamiltonian_training}.

\begin{table}[htbp]
\centering
\caption{Training and validation datasets for the
Wannier Hamiltonian and position-operator matrices.}
\label{tab:si_hamiltonian_training}
\begin{tabular}{lccc}
\hline
Atoms & Configurations & Train & Val. \\
\hline
192 & 1199 & 1139 & 60 \\
384 & 240  & 228  & 12 \\
\hline
Total & 1439 & 1367 & 72 \\
\hline
\end{tabular}
\end{table}

The short-range network consisted of six CGConv-based
message-passing layers~\cite{Xie2018CGCNN}, with 64-dimensional node and
edge features.
The message-passing cutoff and matrix-element prediction
cutoff were set to 6 and 13~\AA, respectively.
Interatomic geometries were encoded using 64 Gaussian
radial basis functions and real spherical harmonics up
to degree $l_{\max}=3$.
Separate readout networks were employed for the onsite
and intersite blocks of the Hamiltonian and
position-operator matrices.
The global volume-dependent branch took the volume
per formula unit as input.
The long-range electrostatic branch in the SR+LR model
used a Gaussian width of $\sigma=4$~\AA\ and a
reciprocal-space length parameter of $d_l=12$~\AA.
The SR and SR+LR models differed only in the inclusion
of the long-range branch.
All network parameters within each model were
optimized jointly.

During the final training stage, both models were trained independently using the same
loss function,
\begin{equation}
    \mathcal{L}
    =
    \mathcal{L}_{H,\mathrm{on}}
    +
    \mathcal{L}_{H,\mathrm{off}}
    +
    \mathcal{L}_{r,\mathrm{on}}
    +
    \mathcal{L}_{r,\mathrm{off}}
    +
    \mathcal{L}_{\mathrm{Herm}},
    \label{eq:si_hamiltonian_loss}
\end{equation}
where the first four terms denote the mean-squared
errors of the corresponding valid matrix elements,
and $\mathcal{L}_{\mathrm{Herm}}$ penalizes deviations
from Hamiltonian Hermiticity.
Diagonal onsite Hamiltonian elements were assigned
a weight of 10, while all other matrix elements
were assigned a weight of 1 within their respective
loss terms.

Both models were optimized using AdamW with a weight
decay of $10^{-2}$.
The final training was performed with a learning rate
of $10^{-4}$ and a batch size of 4.
Symmetry-based data augmentation was employed during
the training of both models.
For each model, the checkpoint with the lowest
validation loss was selected for subsequent
electronic-structure and optical calculations.

\subsection{Independent test datasets}
\label{sec:si_test_datasets}
The interatomic potentials were evaluated on 40 configurations
sampled from 20~ps NPT trajectories of four different supercell
geometries at 150, 300, and 450~K with a time step of 0.5~fs
(Table~\ref{tab:si_potential_test}).
The DFT energies, forces, and stresses were calculated
using wavefunction/charge-density cutoffs of $100/400$~Ry.

\begin{table}[htbp]
\centering
\caption{Test datasets for the interatomic potentials.
The external pressure was 1~atm at 300~K and 0~GPa
at 150 and 450~K.}
\label{tab:si_potential_test}
\begin{tabular}{lrrrrr}
\hline
Supercell & Atoms & 150~K & 300~K & 450~K & Total \\
\hline
$2\times2\times2$
& 96 & 4 & 4 & 4 & 12 \\
$4\times2\sqrt{2}\times\sqrt{2}$
& 192 & 4 & 4 & 4 & 12 \\
$8\times\sqrt{2}\times\sqrt{2}$
& 192 & 4 & 4 & 4 & 12 \\
$16\times\sqrt{2}\times\sqrt{2}$
& 384 & -- & 4 & -- & 4 \\
\hline
Total & & 12 & 16 & 12 & 40 \\
\hline
\end{tabular}
\end{table}

The Wannier Hamiltonian models were evaluated on 35 configurations
sampled from 20~ps NPT simulations of nine different supercell
geometries at 300~K and 1~atm, with a time step of 0.5~fs
(Table~\ref{tab:si_hamiltonian_test}).
The DFT calculations employed
wavefunction/charge-density cutoffs of $50/200$~Ry.
None of the test configurations were included in either
the training or validation datasets.

\begin{table}[htbp]
\centering
\caption{Test datasets for the Wannier Hamiltonian models
at 300~K and 1~atm.}
\label{tab:si_hamiltonian_test}
\begin{tabular}{lrr}
\hline
Supercell & Atoms & Configurations \\
\hline
$2\times2\times2$                & 96   & 4 \\
$4\times\sqrt{2}\times\sqrt{2}$  & 96   & 4 \\
$4\times2\sqrt{2}\times\sqrt{2}$ & 192  & 4 \\
$8\times\sqrt{2}\times\sqrt{2}$  & 192  & 4 \\
$12\times\sqrt{2}\times\sqrt{2}$ & 288  & 4 \\
$16\times\sqrt{2}\times\sqrt{2}$ & 384  & 4 \\
$20\times\sqrt{2}\times\sqrt{2}$ & 480  & 4 \\
$2\times8\times8$                & 1536 & 4 \\
$6\times6\times6$                & 2592 & 3 \\
\hline
Total & & 35 \\
\hline
\end{tabular}
\end{table}

\FloatBarrier
\section{Validation and large-scale applications of the interatomic potential}
\label{sec:si_potential_validation}

\subsection{Energy, force, and stress prediction errors}
\label{sec:si_mlff_errors}

Table~\ref{tab:si_mlff_errors} compares the root-mean-square
errors (RMSEs) of MACE and MACE--LES on the test dataset
described in Section~\ref{sec:si_test_datasets}.
MACE--LES consistently reduces the errors in energy, forces,
and stress across all ten test conditions.

\begin{table}[htbp]
\centering
\caption{Energy, force, and stress RMSEs of MACE and
MACE--LES relative to DFT.
Stress RMSEs are evaluated over the six independent
tensor components.
The lower errors are highlighted in bold.}
\label{tab:si_mlff_errors}

\resizebox{\linewidth}{!}{%
\begin{tabular}{llr rrr rrr}
\toprule
\multicolumn{1}{c}{$T$ (K)} &
\multicolumn{1}{c}{Supercell} &
\multicolumn{1}{c}{Atoms} &
\multicolumn{3}{c}{MACE} &
\multicolumn{3}{c}{MACE--LES} \\
\cmidrule(lr){4-6}\cmidrule(lr){7-9}
& & &
$E$ (meV/atom) & $F$ (meV/\AA) & Stress (GPa) &
$E$ (meV/atom) & $F$ (meV/\AA) & Stress (GPa) \\
\midrule
150 & $2\times2\times2$ & 96
& 0.169 & 7.03 & 0.0073
& \textbf{0.082} & \textbf{2.42} & \textbf{0.0043} \\

150 & $4\times2\sqrt{2}\times\sqrt{2}$ & 192
& 0.169 & 11.25 & 0.0067
& \textbf{0.040} & \textbf{4.32} & \textbf{0.0038} \\

150 & $8\times\sqrt{2}\times\sqrt{2}$ & 192
& 0.094 & 12.44 & 0.0059
& \textbf{0.064} & \textbf{2.19} & \textbf{0.0025} \\

\addlinespace[2pt]

300 & $2\times2\times2$ & 96
& 0.322 & 10.26 & 0.0091
& \textbf{0.111} & \textbf{3.79} & \textbf{0.0049} \\

300 & $4\times2\sqrt{2}\times\sqrt{2}$ & 192
& 0.316 & 14.44 & 0.0093
& \textbf{0.026} & \textbf{5.94} & \textbf{0.0055} \\

300 & $8\times\sqrt{2}\times\sqrt{2}$ & 192
& 0.085 & 13.15 & 0.0081
& \textbf{0.047} & \textbf{3.45} & \textbf{0.0036} \\

300 & $16\times\sqrt{2}\times\sqrt{2}$ & 384
& 0.107 & 17.54 & 0.0051
& \textbf{0.042} & \textbf{3.63} & \textbf{0.0035} \\

\addlinespace[2pt]

450 & $2\times2\times2$ & 96
& 0.303 & 12.24 & 0.0185
& \textbf{0.095} & \textbf{5.22} & \textbf{0.0069} \\

450 & $4\times2\sqrt{2}\times\sqrt{2}$ & 192
& 0.292 & 15.14 & 0.0162
& \textbf{0.082} & \textbf{7.40} & \textbf{0.0076} \\

450 & $8\times\sqrt{2}\times\sqrt{2}$ & 192
& 0.095 & 19.62 & 0.0122
& \textbf{0.060} & \textbf{5.32} & \textbf{0.0058} \\
\bottomrule
\end{tabular}%
}
\end{table}

\subsection{Structural and vibrational properties}
\label{sec:si_structural_vibrational}

\begin{figure}[htbp]
    \centering
    \includegraphics[width=0.65\linewidth]{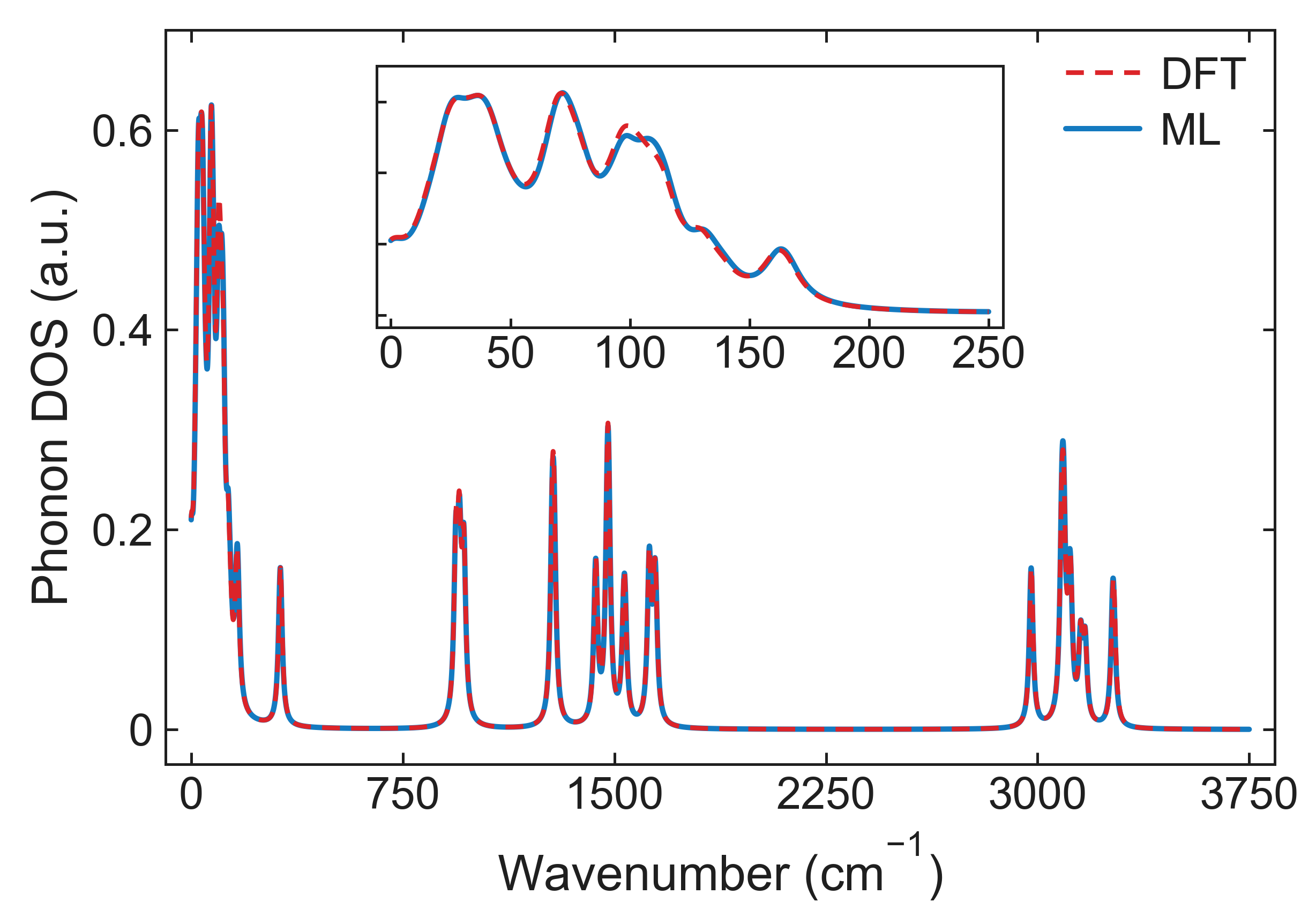}
    \caption{\textbf{Phonon density of states.}
    Comparison between DFT and MACE--LES results within
    the $\Gamma$-point approximation.
    The inset shows the low-frequency region
    (0--250~cm$^{-1}$).}
    \label{fig:si_phonon_dos}
\end{figure}

The MACE--LES potential closely reproduces the DFT phonon
density of states (DOS) within the $\Gamma$-point
approximation, including the low-frequency vibrational
features (Fig.~\ref{fig:si_phonon_dos}).

\begin{figure}[htbp]
    \centering
    \includegraphics[width=\linewidth]{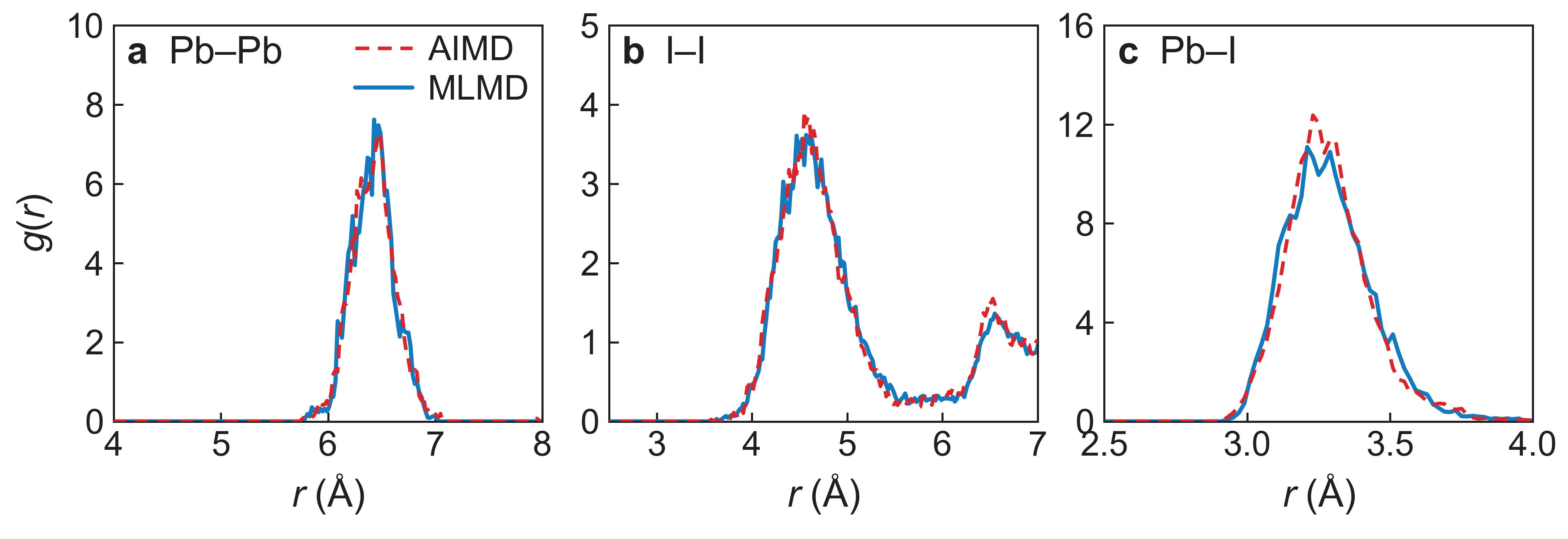}
    \caption{\textbf{Radial distribution functions at 300~K.}
    Comparison between MLMD (8--10~ps) and AIMD (2--4~ps)
    for a $6\times\sqrt{2}\times\sqrt{2}$ MAPbI$_3$
    supercell.
    \textbf{a}, Pb--Pb;
    \textbf{b}, I--I;
    \textbf{c}, Pb--I.}
    \label{fig:si_rdf}
\end{figure}

Radial distribution functions (RDFs) were calculated
from MLMD and AIMD trajectories of a
$6\times\sqrt{2}\times\sqrt{2}$ MAPbI$_3$ supercell
at 300~K using equal sampling windows of 2~ps.
The resulting Pb--Pb, I--I, and Pb--I RDFs exhibit
similar peak positions and profiles
(Fig.~\ref{fig:si_rdf}).

\subsection{Million-atom molecular dynamics of MAPbI$_3$}
\label{sec:si_million_atom_md}

\begin{figure}[!htbp]
    \centering
    \includegraphics[width=0.65\linewidth]
    {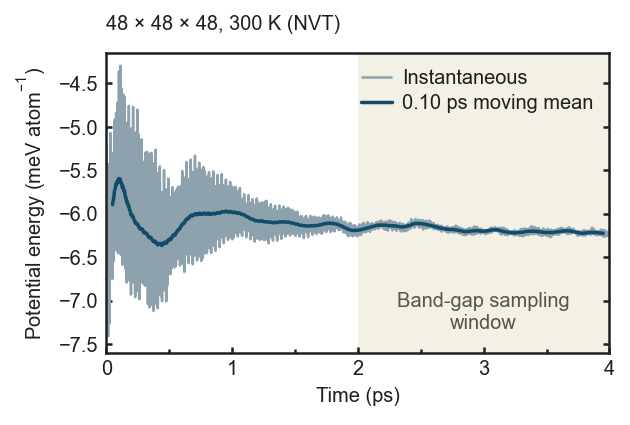}
    \caption{\textbf{Potential energy evolution during
    million-atom molecular dynamics.}
    Potential energy per atom during the 4~ps NVT
    simulation of a $48\times48\times48$ MAPbI$_3$
    supercell at 300~K.
    The light and dark curves represent the instantaneous
    potential energy and its 0.10~ps moving average,
    respectively.
    The shaded region indicates the sampling window
    for subsequent band-gap calculations.}
    \label{fig:si_48_energy}
\end{figure}

Using spatial domain decomposition and particle-mesh
Ewald (PME) acceleration~\cite{Essmann1995SPME}, we performed a 4~ps NVT
simulation at 300~K for a $48\times48\times48$
MAPbI$_3$ supercell containing 1,327,104 atoms.
Figure~\ref{fig:si_48_energy} shows the evolution
of the potential energy per atom.
Following the initial transient, the 0.10~ps moving
average exhibits relatively small variations during
the latter half of the trajectory.
Configurations from the 2--4~ps interval were selected
for subsequent band-gap calculations.

\begin{figure}[htbp]
    \centering
    \includegraphics[width=\linewidth]
    {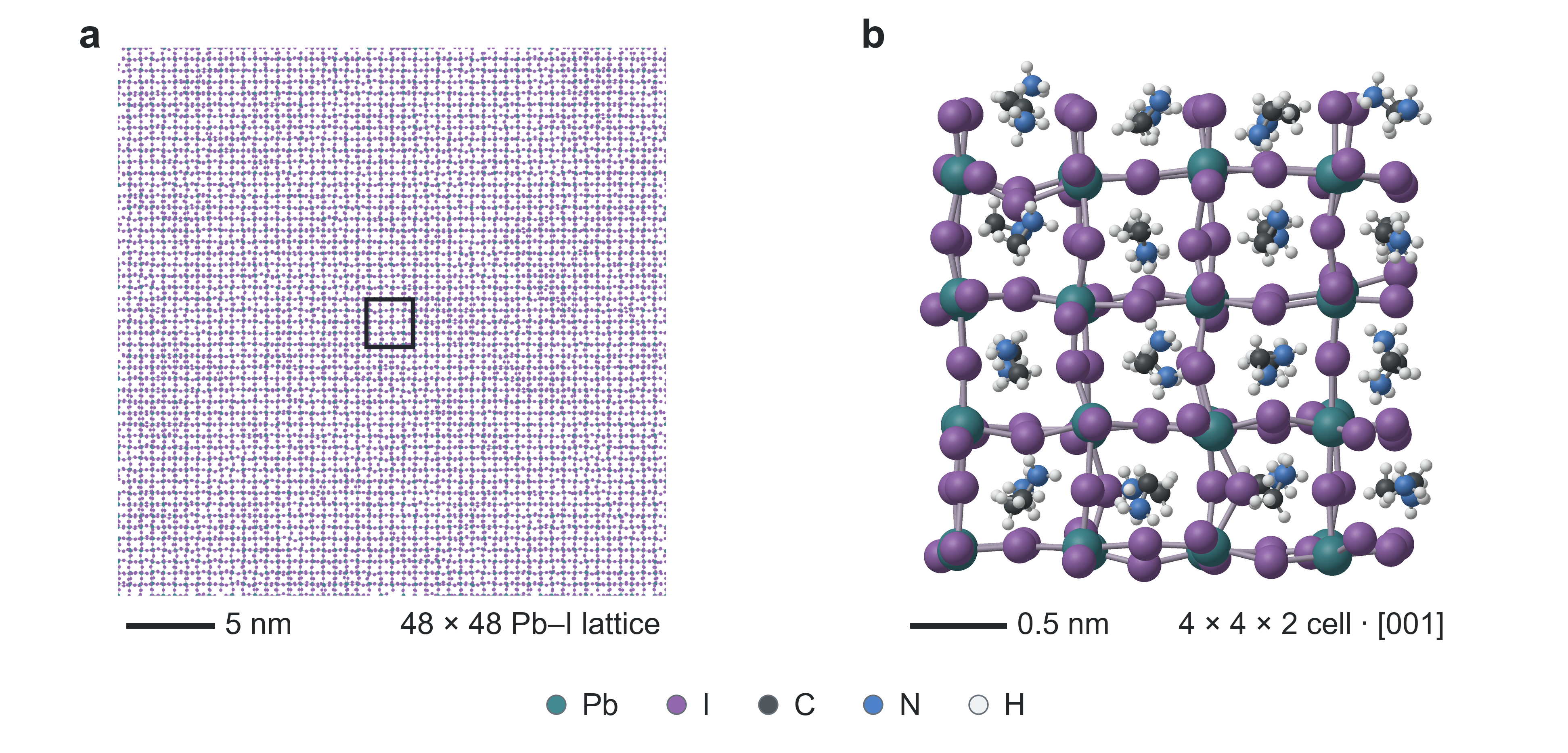}
    \caption{\textbf{Atomic configuration from
million-atom molecular dynamics.}
\textbf{a}, Top view of a $48\times48\times2$
section extracted along the [001] direction
from the final configuration.
Methylammonium ions are omitted for visual clarity
but are included in the MD simulation.
\textbf{b}, Enlarged view of the
$4\times4\times2$ region highlighted in
\textbf{a}, showing the local Pb--I lattice
and methylammonium orientations.
Scale bars: 5~nm (\textbf{a}) and
0.5~nm (\textbf{b}).}
    \label{fig:si_48_section}
\end{figure}

Figure~\ref{fig:si_48_section} shows a
$48\times48\times2$ section extracted along the
[001] direction from the final configuration at 4~ps,
together with an enlarged view of the local Pb--I
lattice and methylammonium orientations.

\FloatBarrier
\section{Computational performance of large-scale
molecular dynamics and Hamiltonian prediction}
\label{sec:si_scalable_implementation}

The computational performance of spatial domain decomposition
and PME was evaluated using a $16\times16\times16$ MAPbI$_3$
supercell containing 49,152 atoms on a single GPU.

As shown in Table~\ref{tab:si_domain_performance},
increasing the number of spatial domains from one to eight
reduces peak allocated GPU memory by 63.5\%, at the cost
of additional computation.
The maximum force-component difference between the two
calculations is $2.10\times10^{-6}$~eV/\AA.

\begin{table}[htbp]
\centering
\caption{Memory and computational cost of spatial domain
decomposition for a $16\times16\times16$ MAPbI$_3$
supercell containing 49,152 atoms on a single GPU. Both calculations employed a $96^3$ PME grid.}
\label{tab:si_domain_performance}
\begin{tabular}{lrrr}
\toprule
Performance metric & 1 domain & 8 domains & Change \\
\midrule
Peak allocated GPU memory (GiB)
& 62.94 & \textbf{22.98} & $-63.5\%$ \\
Wall time per NVT step (s)
& 2.995 & 6.610 & $+120.7\%$ \\
\bottomrule
\end{tabular}
\end{table}

Compared with direct reciprocal-space Ewald summation,
PME accelerates the long-range electrostatic evaluation
by factors of 1.80 and 1.91 without and with explicit
strain derivatives, respectively
(Table~\ref{tab:si_pme_performance}).
The RMS difference in explicit electrostatic force
components between the two methods is
$8.29\times10^{-7}$~eV/\AA, and the long-range energy
difference is 0.0363~meV/atom.

\begin{table}[htbp]
\centering
\caption{Performance comparison of direct reciprocal-space
Ewald summation and PME for a 49,152-atom MAPbI$_3$
supercell on a single GPU.
Both methods used identical atomic coordinates and
latent multipoles.
PME employed sixth-order B-spline interpolation on a $96^3$ grid.
Timings include the evaluation of long-range energy and
its derivatives with respect to atomic coordinates and
latent multipoles, with or without explicit strain
derivatives.
Values are reported as the mean $\pm$ sample standard
deviation of six measurements after two warm-up runs.}
\label{tab:si_pme_performance}
\begin{tabular}{lccc}
\toprule
Calculation & Direct Ewald (s) & PME (s) & Speedup \\
\midrule
Without strain derivatives
& $1.284\pm0.037$
& $\mathbf{0.713\pm0.034}$
& $1.80\times$ \\
With strain derivatives
& $2.210\pm0.001$
& $\mathbf{1.155\pm0.022}$
& $1.91\times$ \\
\bottomrule
\end{tabular}
\end{table}

The runtime breakdown of the million-atom MD simulation
described in Section~\ref{sec:si_million_atom_md}
is presented in Table~\ref{tab:si_million_atom_performance}.
On four GPUs, the mean wall time per NVT
step is 30.317~s.
The PME energy and derivative evaluation accounts for
3.46\% of the total wall time, whereas local network
recomputation and backpropagation dominate the
computational cost.

\begin{table}[htbp]
\centering
\caption{Runtime breakdown of million-atom molecular
dynamics for a $48\times48\times48$ MAPbI$_3$ supercell
containing 1,327,104 atoms.
The simulation was performed using four GPUs,
64 spatial domains, and a $384^3$ PME grid.
Wall times are averaged over 8,000 NVT steps.
The remaining time is calculated as the difference
between the total wall time and the sum of the three
main computational stages.}
\label{tab:si_million_atom_performance}
\begin{tabular}{lrr}
\toprule
Computational stage & Wall time (s/step) & Fraction (\%) \\
\midrule
Local network forward evaluation
& 9.837 & 32.45 \\
PME energy and derivative evaluation
& 1.050 & 3.46 \\
Local network recomputation and backpropagation
& 19.009 & 62.70 \\
Remaining operations
& 0.421 & 1.39 \\
\midrule
\textbf{Total}
& \textbf{30.317} & \textbf{100.00} \\
\bottomrule
\end{tabular}
\end{table}

The computational performance of Hamiltonian prediction
was evaluated using three configurations of the
$48\times48\times48$ MAPbI$_3$ supercell containing
1,327,104 atoms, sampled from the NVT trajectory at
300~K.
On a single GPU, with the model
already loaded, the network forward evaluation took
$16.36\pm0.10$~s, while the complete generation of the
scalar-relativistic SR+LR Hamiltonian, including the
volume-dependent energy shift, took $17.47\pm0.20$~s.
The latter includes reading atomic coordinates,
graph construction, Hamiltonian prediction, and
writing the real-space Hamiltonian $H(\mathbf{R})$
to disk with synchronization.
The reported values are the mean and sample standard
deviation across the three configurations.
SOC and band-edge eigenvalue calculations are not
included in these timings.

\FloatBarrier
\section{Volume dependence of band-edge energies}
\label{sec:si_volume_dependence}

\begin{figure}[htbp]
    \centering
    \includegraphics[width=\linewidth]{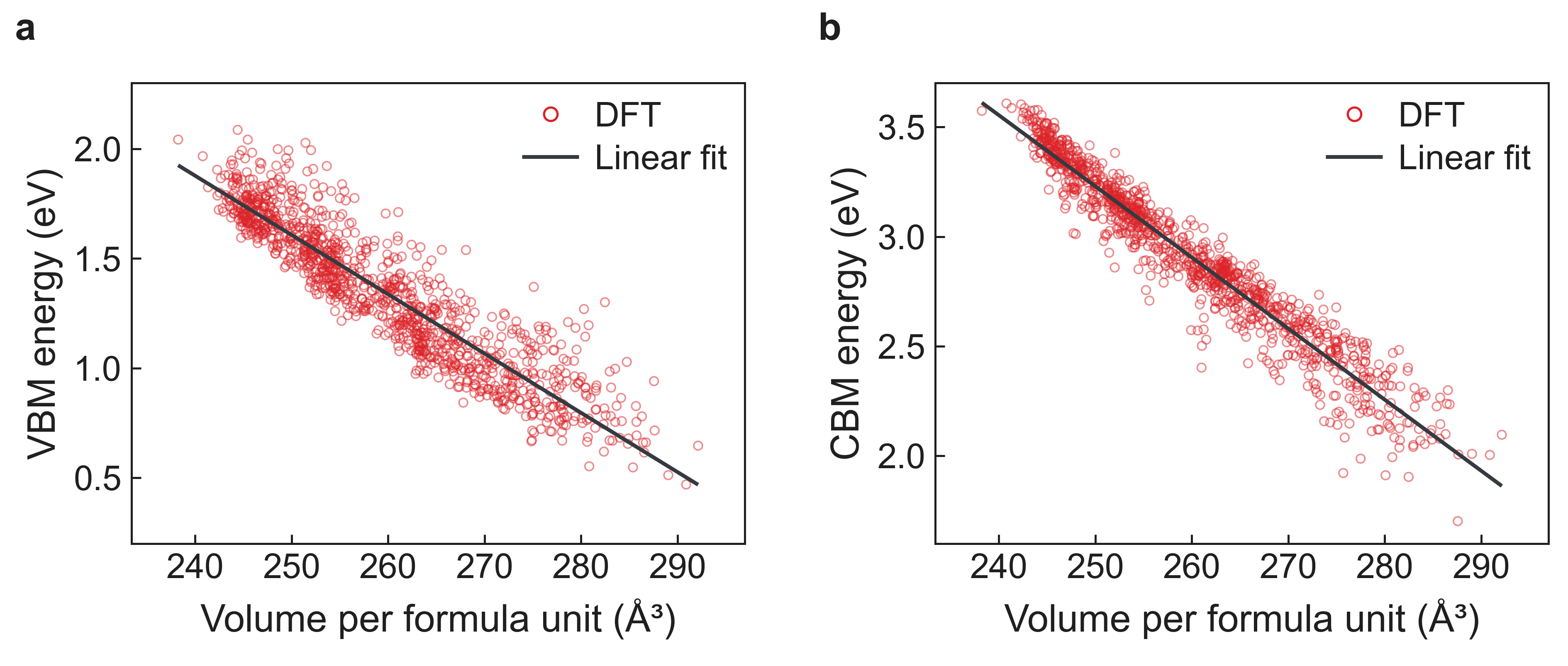}
    \caption{\textbf{Volume dependence of band-edge energies
    in the Wannier Hamiltonian dataset.}
    \textbf{a}, Valence-band maximum (VBM).
    \textbf{b}, Conduction-band minimum (CBM).
    Both quantities are shown as functions of the volume
    per formula unit.
    Solid lines indicate linear fits.}
    \label{fig:si_volume_dependence}
\end{figure}

Figure~\ref{fig:si_volume_dependence} shows the dependence
of the valence-band maximum (VBM) and conduction-band
minimum (CBM) on the volume per formula unit in the
Wannier Hamiltonian dataset.
Both band-edge energies decrease approximately linearly
with increasing volume, with scatter arising from
structural fluctuations.
Thus, in addition to local structural distortions,
global volume variations are associated with a systematic
shift of the band-edge energies.
This trend motivates the inclusion of a volume-dependent
energy shift in the Hamiltonian model.

\FloatBarrier
\section{Hamiltonian construction and diagonalization}
\label{sec:si_hamiltonian_construction}

The predicted onsite and hopping matrix elements are
assembled into the real-space Wannier Hamiltonian
$H_{i\alpha,j\beta}(\mathbf R)$, where $i,j$ denote
atomic sites, $\alpha,\beta$ denote Wannier orbitals,
and $\mathbf R$ is a supercell lattice translation.
Hopping terms are included within a cutoff of 13~\AA.

The reciprocal-space Hamiltonian is constructed as
\begin{equation}
    H_{i\alpha,j\beta}(\mathbf k)
    =
    \sum_{\mathbf R}
    H_{i\alpha,j\beta}(\mathbf R)
    e^{i\mathbf k\cdot\mathbf R}.
\end{equation}
Hermiticity is enforced through
\begin{equation}
    \overline{\mathbf H}(\mathbf k)
    =
    \frac{1}{2}
    \left[
        \mathbf H(\mathbf k)
        +
        \mathbf H^\dagger(\mathbf k)
    \right].
\end{equation}
The electronic eigenvalues and eigenstates are obtained
by solving
\begin{equation}
    \overline{\mathbf H}(\mathbf k)
    \mathbf c_{n\mathbf k}
    =
    \varepsilon_{n\mathbf k}
    \mathbf c_{n\mathbf k}.
\end{equation}

For large supercells, electronic-structure
calculations can be restricted to the $\Gamma$ point,
at which the Hamiltonian reduces to
\begin{equation}
    \mathbf H(\Gamma)
    =
    \sum_{\mathbf R}\mathbf H(\mathbf R).
\end{equation}
Furthermore, the finite hopping cutoff enables sparse matrix assembly.
The sparsity of the Hamiltonian is preserved upon
inclusion of the long-range electrostatic interactions
and the volume-dependent energy shift, as both
contribute only to diagonal matrix elements.

For smaller supercells, the eigenvalues and eigenvectors
are obtained through full diagonalization. For larger
supercells, we compute the band-edge eigenstates at $\Gamma$
using the folded-spectrum method~\cite{Wang1994FoldedSpectrum}
with the Lanczos eigensolver in CuPy~\cite{Okuta2017CuPy},
avoiding full diagonalization of the Hamiltonian.

\FloatBarrier
\section{Hamiltonian prediction accuracy and scalability}

\subsection{Comparison of SR and SR+LR models}
\label{sec:si_hamiltonian_accuracy}

Table~\ref{tab:si_hamiltonian_transfer} reports the mean
absolute errors (MAEs) of the predicted Wannier Hamiltonian
and near-gap electronic structure for the SR and SR+LR
models on the independent test dataset described in
Section~\ref{sec:si_test_datasets}.
The two models were trained independently on the same
dataset, with and without the explicit long-range
electrostatic branch. The SR+LR model consistently achieves lower MAEs than
the SR model for all four error metrics across the
nine tested supercell geometries, with particularly
pronounced improvements in elongated supercells.

\begin{figure}[htbp]
    \centering
    \includegraphics[width=\linewidth]
    {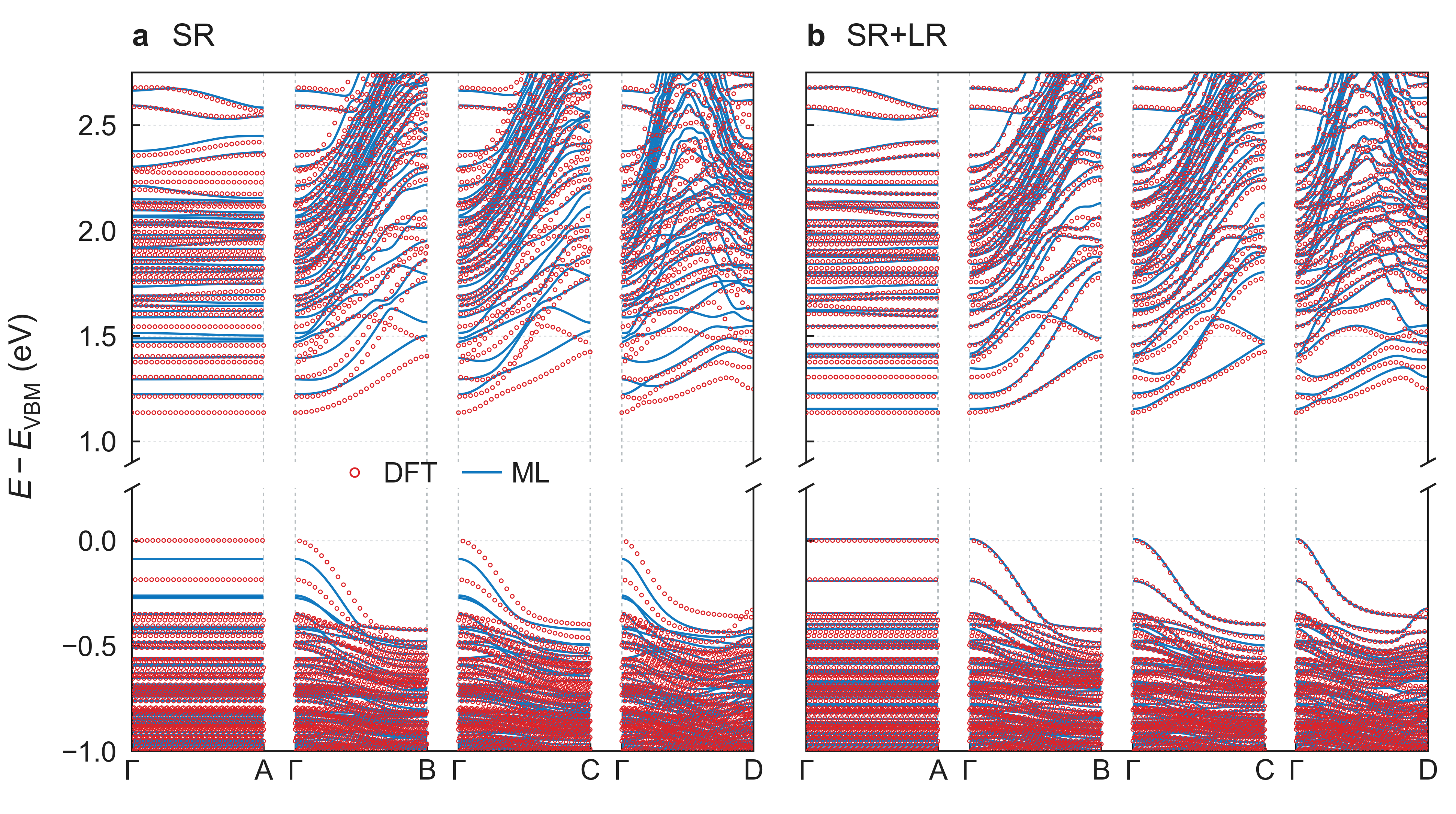}
    \caption{
    Comparison of DFT and machine-learned band structures
    for a representative $12\times\sqrt{2}\times\sqrt{2}$
    supercell containing 288 atoms using the
    (\textbf{a}) SR and (\textbf{b}) SR+LR models.
    Red open circles and blue solid lines represent
    the DFT bands and the predicted
    bands, respectively.
    The band structures are plotted along four separate
    paths: $\Gamma$--A, $\Gamma$--B, $\Gamma$--C,
    and $\Gamma$--D.
    The $k$ points $\Gamma$, A, B, C, and D correspond to
    $(0,0,0)$, $(0.5,0,0)$, $(0,0.5,0)$, $(0,0,0.5)$,
    and $(0.5,0.5,0.5)$, respectively, in fractional
    coordinates of the supercell reciprocal lattice.
    All energies are referenced to the DFT valence-band maximum of the same configuration.}
    \label{fig:si_hamiltonian_bands_12sqrt2}
\end{figure}

\begin{figure}[htbp]
    \centering
    \includegraphics[width=\linewidth]
{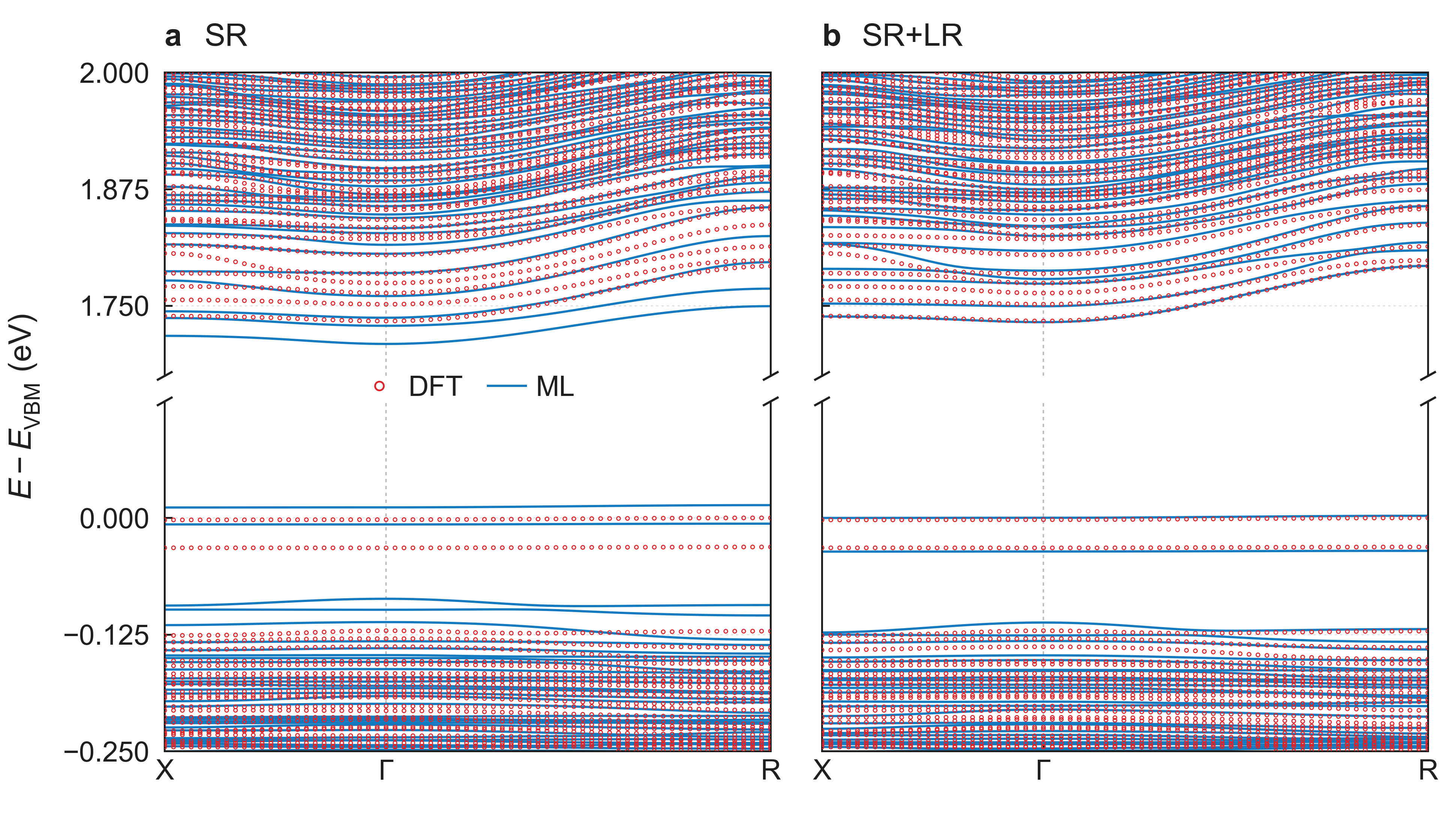}
    \caption{Comparison of DFT and machine-learned band structures
    for a representative
    $6\times6\times6$ MAPbI$_3$ supercell containing
    2,592 atoms using the
    (\textbf{a}) SR and (\textbf{b}) SR+LR models.
    Red open circles and blue solid lines represent
    the DFT bands and the predicted
    bands, respectively.
    The band structures are plotted along the
    X--$\Gamma$--R path.
    All energies are referenced to the DFT valence-band maximum of the same configuration.}
    \label{fig:si_hamiltonian_bands_6x6x6}
\end{figure}

Figures~\ref{fig:si_hamiltonian_bands_12sqrt2} and
\ref{fig:si_hamiltonian_bands_6x6x6} compare the near-gap
band structures of representative
$12\times\sqrt{2}\times\sqrt{2}$ and $6\times6\times6$
supercells, respectively, with the latter being the
largest system benchmarked against DFT in this work.
The SR+LR model provides closer agreement with the
DFT results for both supercells.

\begin{table}[htbp]
\centering
\caption{Mean absolute errors (meV) of the Wannier
Hamiltonian and near-gap electronic structure predicted
by the SR and SR+LR models across different supercell
sizes and shapes.
Hopping denotes intersite matrix elements between
atomic sites separated by less than 13~\AA,
including periodic images.
The hopping MAE is evaluated for each configuration
and then averaged with equal weight.
The near-gap bands comprise the ten highest valence
and ten lowest conduction bands.
Boldface indicates the lower error in each paired
comparison.}
\label{tab:si_hamiltonian_transfer}

\setlength{\tabcolsep}{4.5pt}
\renewcommand{\arraystretch}{1.12}

\resizebox{\linewidth}{!}{%
\begin{tabular}{lrrrrrrrrr}
\toprule
Supercell & Atoms
& \multicolumn{2}{c}{Hopping}
& \multicolumn{2}{c}{Diagonal onsite}
& \multicolumn{2}{c}{Band gap}
& \multicolumn{2}{c}{10V + 10C bands} \\
\cmidrule(lr){3-4}
\cmidrule(lr){5-6}
\cmidrule(lr){7-8}
\cmidrule(lr){9-10}
& & SR & SR+LR
& SR & SR+LR
& SR & SR+LR
& SR & SR+LR \\
\midrule

$2\times2\times2$ & 96
& 2.61 & \textbf{2.21}
& 22.09 & \textbf{4.71}
& 28.52 & \textbf{8.73}
& 18.31 & \textbf{10.61} \\

$4\times\sqrt{2}\times\sqrt{2}$ & 96
& 2.56 & \textbf{2.20}
& 23.80 & \textbf{5.00}
& 28.11 & \textbf{14.17}
& 19.38 & \textbf{11.07} \\

$4\times2\sqrt{2}\times\sqrt{2}$ & 192
& 2.59 & \textbf{2.20}
& 23.55 & \textbf{6.83}
& 40.46 & \textbf{15.59}
& 13.07 & \textbf{8.31} \\

$8\times\sqrt{2}\times\sqrt{2}$ & 192
& 2.48 & \textbf{2.16}
& 26.81 & \textbf{6.18}
& 36.21 & \textbf{27.38}
& 15.63 & \textbf{9.59} \\

$12\times\sqrt{2}\times\sqrt{2}$ & 288
& 2.51 & \textbf{2.20}
& 65.77 & \textbf{16.51}
& 94.56 & \textbf{29.43}
& 32.58 & \textbf{14.35} \\

$16\times\sqrt{2}\times\sqrt{2}$ & 384
& 2.53 & \textbf{2.20}
& 143.08 & \textbf{13.08}
& 306.59 & \textbf{12.15}
& 127.40 & \textbf{13.19} \\

$20\times\sqrt{2}\times\sqrt{2}$ & 480
& 2.52 & \textbf{2.20}
& 186.65 & \textbf{21.61}
& 415.89 & \textbf{61.60}
& 154.15 & \textbf{18.53} \\

$2\times8\times8$ & 1,536
& 2.59 & \textbf{2.21}
& 30.11 & \textbf{7.89}
& 24.38 & \textbf{10.25}
& 13.75 & \textbf{6.08} \\

$6\times6\times6$ & 2,592
& 2.78 & \textbf{2.41}
& 31.53 & \textbf{8.51}
& 50.59 & \textbf{7.42}
& 22.00 & \textbf{5.69} \\

\bottomrule
\end{tabular}%
}
\end{table}

\FloatBarrier
\subsection{Comparison of LR on and LR off predictions}
\label{sec:si_lr_ablation}

To further examine the explicit long-range contribution
to the predicted Hamiltonian, we evaluated the trained
SR+LR model with the long-range contribution enabled
(LR on) and disabled (LR off), while keeping all network
parameters, hopping terms, and the volume-dependent
energy shift unchanged.

Table~\ref{tab:si_lr_ablation} reports the mean
absolute errors (MAEs) of the predicted Wannier Hamiltonian
and near-gap electronic structure on the independent test
dataset described in Section~\ref{sec:si_test_datasets}.
Across the nine supercell geometries, the hopping MAEs
are identical for LR on and LR off, ranging from
2.16 to 2.41~meV.
Including the explicit long-range onsite contribution
substantially reduces the onsite and band-gap errors,
particularly for elongated supercells extending beyond
the dimensions of the training supercells.

\begin{table}[htbp]
\centering
\caption{Mean absolute errors (meV) of the Wannier
Hamiltonian and near-gap electronic structure obtained
from the trained SR+LR model with the explicit
long-range contribution disabled (LR off) and
enabled (LR on).
Hopping denotes intersite matrix elements between
atomic sites separated by less than 13~\AA,
including periodic images.
The hopping MAE is identical for LR off and LR on
and is evaluated for each configuration
and then averaged with equal weight.
The near-gap bands comprise the ten highest valence
and ten lowest conduction bands.
Boldface indicates the lower error in each paired
comparison.}
\label{tab:si_lr_ablation}

\setlength{\tabcolsep}{4.5pt}
\renewcommand{\arraystretch}{1.12}

\resizebox{\linewidth}{!}{%
\begin{tabular}{lrrrrrrrr}
\toprule
Supercell & Atoms & Hopping
& \multicolumn{2}{c}{Diagonal onsite}
& \multicolumn{2}{c}{Band gap}
& \multicolumn{2}{c}{10V + 10C bands} \\
\cmidrule(lr){4-5}
\cmidrule(lr){6-7}
\cmidrule(lr){8-9}
& & & LR off & LR on
& LR off & LR on
& LR off & LR on \\
\midrule

$2\times2\times2$ & 96 & 2.21
& 9.52 & \textbf{4.71}
& 17.07 & \textbf{8.73}
& \textbf{9.27} & 10.61 \\

$4\times\sqrt{2}\times\sqrt{2}$ & 96 & 2.20
& 27.28 & \textbf{5.00}
& 16.85 & \textbf{14.17}
& 16.05 & \textbf{11.07} \\

$4\times2\sqrt{2}\times\sqrt{2}$ & 192 & 2.20
& 18.45 & \textbf{6.83}
& 18.93 & \textbf{15.59}
& 10.01 & \textbf{8.31} \\

$8\times\sqrt{2}\times\sqrt{2}$ & 192 & 2.16
& 65.60 & \textbf{6.18}
& 77.05 & \textbf{27.38}
& 34.77 & \textbf{9.59} \\

$12\times\sqrt{2}\times\sqrt{2}$ & 288 & 2.20
& 125.37 & \textbf{16.51}
& 295.68 & \textbf{29.43}
& 84.42 & \textbf{14.35} \\

$16\times\sqrt{2}\times\sqrt{2}$ & 384 & 2.20
& 214.99 & \textbf{13.08}
& 546.42 & \textbf{12.15}
& 196.73 & \textbf{13.19} \\

$20\times\sqrt{2}\times\sqrt{2}$ & 480 & 2.20
& 227.19 & \textbf{21.61}
& 649.02 & \textbf{61.60}
& 206.33 & \textbf{18.53} \\

$2\times8\times8$ & 1,536 & 2.21
& 61.53 & \textbf{7.89}
& 134.24 & \textbf{10.25}
& 44.78 & \textbf{6.08} \\

$6\times6\times6$ & 2,592 & 2.41
& 33.23 & \textbf{8.51}
& 92.92 & \textbf{7.42}
& 27.64 & \textbf{5.69} \\

\bottomrule
\end{tabular}%
}
\end{table}

\FloatBarrier
\section{Long-range electrostatic contribution to the Wannier Hamiltonian}
\label{sec:si_lr_hamiltonian}

\subsection{Latent charges and long-range electrostatic potential}

Following latent Ewald summation (LES)~\cite{Cheng2025LES},
we use a multilayer perceptron $F_q$ to predict a scalar
latent charge for each atom $i$ from its final-layer node
features $\mathbf{x}_i^{(L)}$.
For a periodic supercell containing $N$ atoms, charge
neutrality is imposed by subtracting the cell average:
\begin{equation}
    \widetilde q_i = F_q(\mathbf{x}_i^{(L)}),
    \qquad
    q_i = \widetilde q_i
    -\frac{1}{N}\sum_{j=1}^{N}\widetilde q_j,
    \qquad
    \sum_i q_i=0.
    \label{eq:si_charge_neutrality}
\end{equation}
These charges are inferred from Hamiltonian matrix-element
targets rather than from an atomic charge-partitioning scheme.
Their relative values are not required to have a clear
physical meaning.
The neutrality constraint is a choice of the present model,
not a requirement of the original LES formulation.

To construct the effective long-range potential,
we start from the long-range energy expression
of LES~\cite{Cheng2025LES},
\begin{equation}
    U^{\mathrm{LR}}
    =
    \frac{1}{\Omega}
    \sum_{0<|\mathbf{G}|\leq G_{\max}}
    \omega(\mathbf{G})|S(\mathbf{G})|^2
    -
    \frac{\sum_i q_i^2}{\sigma(2\pi)^{3/2}},
    \label{eq:si_lr_energy}
\end{equation}
where $\Omega$ is the supercell volume,
$\omega(\mathbf{G})=
\exp(-\sigma^2|\mathbf{G}|^2/2)/|\mathbf{G}|^2$
is the reciprocal-space kernel, and
$S(\mathbf{G})=\sum_{j=1}^{N}q_j
e^{-i\mathbf{G}\cdot\mathbf{r}_j}$
is the structure factor of the latent charges.
Here, $\sigma$ is the Gaussian smoothing width,
and the reciprocal-space cutoff is defined as
$G_{\max}=2\pi/d_\ell$.
The electrostatic prefactor is absorbed into the
normalization of the latent charges.
The second term represents the Gaussian self-interaction
correction, which can also be absorbed into
the short-range contribution. The effective long-range potential at site $i$
is then given by
\begin{equation}
\begin{aligned}
    \Phi_i^{\mathrm{LR}}
    &=
    \frac{\partial U^{\mathrm{LR}}}{\partial q_i} &=
    \frac{2}{\Omega}
    \sum_{0<|\mathbf{G}|\leq G_{\max}}
    \omega(\mathbf{G})
    \operatorname{Re}\left[S(\mathbf{G})e^{i\mathbf{G}\cdot\mathbf{r}_i}
    \right]
    -
    \frac{2q_i}{\sigma(2\pi)^{3/2}}.
\end{aligned}
\label{eq:si_lr_potential_final}
\end{equation}

\subsection{Zeroth-order contribution in the Wannier representation}

To motivate the form of the long-range Hamiltonian
contribution, we consider the projection of the
effective scalar potential-energy operator
$-\Phi^{\mathrm{rec}}(\mathbf r)$ onto the orthonormal
Wannier basis:
\begin{equation}
\begin{aligned}
    \Delta H_{mn}^{\mathrm{rec}}(\mathbf R)
    &=
    -\langle w_{m,\mathbf 0}|
    \Phi^{\mathrm{rec}}(\mathbf r)
    |w_{n,\mathbf R}\rangle
    \\
    &=
    -\sum_{0<|\mathbf{G}|\leq G_{\max}}
    w_{\mathbf G}S(\mathbf G)
    F_{mn}(\mathbf R,\mathbf G),
\end{aligned}
\label{eq:si_wannier_projection}
\end{equation}
where $w_{\mathbf G}=2\omega(\mathbf G)/\Omega$, $F_{mn}(\mathbf R,\mathbf G)
=\langle w_{m,\mathbf 0}|
e^{i\mathbf G\cdot\mathbf r}
|w_{n,\mathbf R}\rangle$,
and $m=(i,\alpha)$ and $n=(j,\beta)$ denote
the combined atomic and orbital indices.

Assuming that the long-range potential varies slowly
over the spatial extent of the Wannier orbitals,
we use the zeroth-order term of the plane-wave
expansion about a reference position $\mathbf r_c$:
\begin{equation}
\begin{aligned}
    F_{mn}^{(0)}(\mathbf R,\mathbf G)
    &=
    e^{i\mathbf G\cdot\mathbf r_c}
    \langle w_{m,\mathbf 0}|w_{n,\mathbf R}\rangle
    \\
    &=
    e^{i\mathbf G\cdot\mathbf r_c}
    \delta_{mn}\delta_{\mathbf R,\mathbf 0}.
\end{aligned}
\end{equation}
Substitution into Eq.~\eqref{eq:si_wannier_projection}
yields
\begin{equation}
    \Delta H_{mn}^{(0)}(\mathbf R)
    =
    -\delta_{mn}\delta_{\mathbf R,\mathbf 0}
    \Phi^{\mathrm{rec}}(\mathbf r_c).
    \label{eq:si_lr_hamiltonian_zeroth}
\end{equation}

Choosing $\mathbf r_c=\mathbf r_i$ for the diagonal
onsite elements and incorporating the analytic
self-potential subtraction described above,
we obtain the long-range onsite term used in this work:
\begin{equation}
    \Delta H_{i\alpha,j\beta}^{\mathrm{LR}}(\mathbf R)
    =
    -\delta_{ij}\delta_{\alpha\beta}
    \delta_{\mathbf R,\mathbf 0}
    \Phi_i^{\mathrm{LR}}.
    \label{eq:si_lr_hamiltonian}
\end{equation}
The resulting term is proportional to the
identity within each onsite orbital block.

\subsection{Hierarchy of long-range electrostatic contributions}

The Gaussian-smoothed Coulomb kernel preferentially
weights low-$G$ components, while larger supercells
allow for smaller nonzero reciprocal vectors.
For modes satisfying $G\ell_w\ll1$, where $\ell_w$
characterizes the spatial extent of the Wannier
orbitals about the expansion center, the potential
varies slowly on the orbital length scale.
Motivated by the slowly varying potential approximation
in the Wannier representation~\cite{YuCardona2010},
we expand the exponential factor in
$F_{mn}(\mathbf R,\mathbf G)$ about $\mathbf r_c$
to second order:
\begin{equation}
\begin{aligned}
    F_{mn}(\mathbf R,\mathbf G)
    \simeq
    e^{i\mathbf G\cdot\mathbf r_c}
    \bigg[
        &\delta_{mn}\delta_{\mathbf R,\mathbf 0}
        +i\mathbf G\cdot\mathbf d_{mn}
        \\
        &-\frac{1}{2}
        \mathbf G^{\mathrm T}\mathbf Q_{mn}\mathbf G
    \bigg],
\end{aligned}
\label{eq:si_potential_expansion}
\end{equation}
where
\begin{equation}
\begin{aligned}
    \mathbf d_{mn}
    &=
    \langle w_{m,\mathbf 0}|
    \mathbf x
    |w_{n,\mathbf R}\rangle,
    \\
    \mathbf Q_{mn}
    &=
    \langle w_{m,\mathbf 0}|
    \mathbf x\otimes\mathbf x
    |w_{n,\mathbf R}\rangle
\end{aligned}
\end{equation}
are the first- and second-order position moments
in the Wannier representation, respectively,
with $\mathbf x=\mathbf r-\mathbf r_c$.
The first-order moment is related to the Wannier
position matrix by
$\mathbf d_{mn}=\mathbf r_{mn}(\mathbf R)
-\mathbf r_c\delta_{mn}\delta_{\mathbf R,\mathbf 0}$.

Substituting Eq.~\eqref{eq:si_potential_expansion}
into Eq.~\eqref{eq:si_wannier_projection} yields
\begin{equation}
\begin{aligned}
    \Delta H_{mn}^{\mathrm{rec}}(\mathbf R)
    \simeq&
    -\delta_{mn}\delta_{\mathbf R,\mathbf 0}
    \Phi_c^{\mathrm{rec}}
    \\
    &+\mathbf d_{mn}\cdot\mathbf E_c^{\mathrm{rec}}
    +\frac{1}{2}
    \mathbf Q_{mn}:\mathbf T_c^{\mathrm{rec}},
\end{aligned}
\label{eq:si_higher_order_hamiltonian}
\end{equation}
where $\mathbf E^{\mathrm{rec}}=-\nabla\Phi^{\mathrm{rec}}$
and $\mathbf T^{\mathrm{rec}}=-\nabla\nabla\Phi^{\mathrm{rec}}$
are the effective electric field and its gradient,
respectively, with all fields evaluated at $\mathbf r_c$.
The colon denotes double Cartesian contraction.
The higher-order terms can introduce orbital-dependent
onsite shifts and off-diagonal couplings. Since spatial differentiation introduces a factor
of $\mathbf G$ in reciprocal space, the kernels
associated with $\Phi^{\mathrm{rec}}$,
$\mathbf E^{\mathrm{rec}}$, and $\mathbf T^{\mathrm{rec}}$
scale as $G^{-2}$, $G^{-1}$, and $G^0$ at low $G$,
respectively.
This hierarchy motivates using the zeroth-order
term in the present model and provides a
systematic route to incorporating higher-order
electrostatic contributions in Hamiltonian learning.

\FloatBarrier
\section{Band-edge spatial distributions and inverse participation ratios}
\label{sec:si_bandedge_soc}

\subsection{Band-edge spatial distributions}
\label{sec:si_bandedge_distributions}

The band-edge eigenstates at the $\Gamma$ point
were obtained using the diagonalization procedure
described in
Section~\ref{sec:si_hamiltonian_construction}.
The probability weight associated with atom $i$
is defined as
\begin{equation}
    w_i=\frac{1}{D}
    \sum_{a=1}^{D}
    \sum_{\alpha\in i,s}
    \left|c_{\alpha s}^{(a)}\right|^2,
    \qquad
    \sum_i w_i=1,
    \label{eq:si_atomic_weight}
\end{equation}
where $c_{\alpha s}^{(a)}$ denotes the expansion
coefficient of the $a$-th band-edge eigenstate in the Wannier basis,
with orbital index $\alpha$ and spin index $s$.
The inner sum runs over all orbitals associated
with atom $i$ and all spin components.
We take $D=1$ without SOC and average over the
two Kramers-degenerate states ($D=2$) with SOC.

To visualize the band-edge spatial distributions,
the atomic probability weights were projected along
the $z$ direction onto the $xy$ plane.
The projected probability density is defined as
\begin{equation}
    \rho_{xy}(B)
    =
    \frac{1}{\Delta x\Delta y}
    \sum_{i:(x_i,y_i)\in B}w_i,
    \label{eq:si_projected_density}
\end{equation}
where $B$ denotes a two-dimensional grid cell
with dimensions $\Delta x$ and $\Delta y$.
The summation includes all atoms whose $(x_i,y_i)$
coordinates lie within the two-dimensional grid
cell $B$, regardless of their $z_i$ coordinates.

\begin{figure}[htbp]
    \centering
    \includegraphics[width=0.92\textwidth]
    {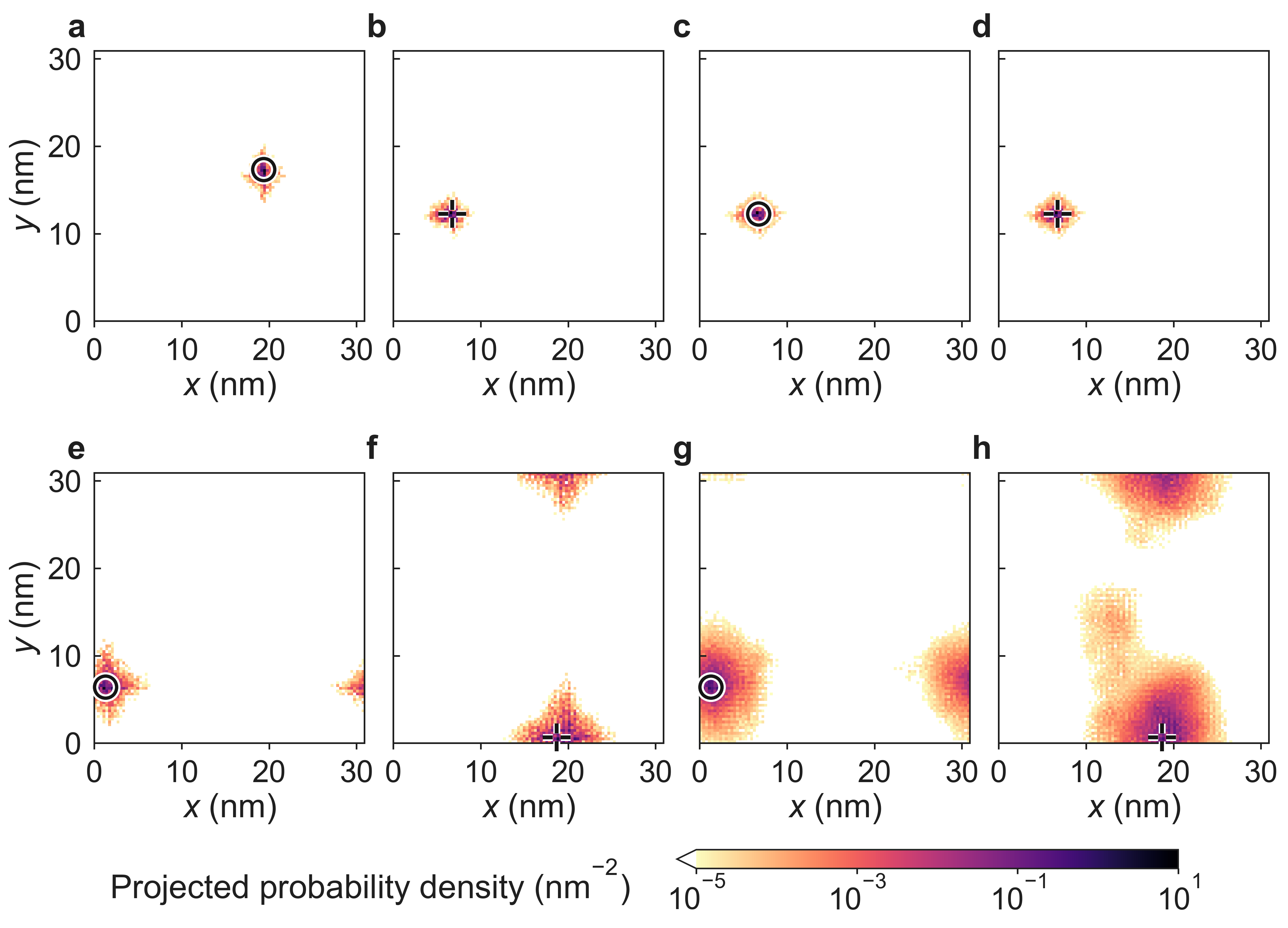}
    \caption{
    Spatial distributions of band-edge states in a
    million-atom MAPbI$_3$ supercell at 300~K.
    (\textbf{a--d}) VBM and (\textbf{e--h}) CBM
    probability densities projected onto the $xy$
    plane for the same atomic configuration.
    The first two columns show results from the SR
    and SR+LR models without SOC, and the last two
    columns show the corresponding results with SOC.
    Open circles and crosses mark the projected
    positions of the atoms with the largest band-edge
    probability weights in the SR and SR+LR models,
    respectively.
    All panels share the same logarithmic color scale.
    }
    \label{fig:si_bandedge_maps}
\end{figure}

Figure~\ref{fig:si_bandedge_maps} compares the
band-edge spatial distributions for the same
MD snapshot of a $48\times48\times48$ supercell
at 300~K.
The VBM remains localized in all four cases,
whereas the CBM is more sensitive to SOC and
long-range electrostatics.
Without SOC, both the SR and SR+LR models yield
localized CBM states, although their spatial
distributions differ.
With SOC, the CBM becomes more spatially extended
in both models than in the corresponding results
without SOC, while the SR and SR+LR models still
predict different spatial distributions.

\subsection{Inverse participation ratios}
\label{sec:si_inverse_participation}

\begin{figure}[htbp]
    \centering
    \includegraphics[width=0.94\linewidth]
    {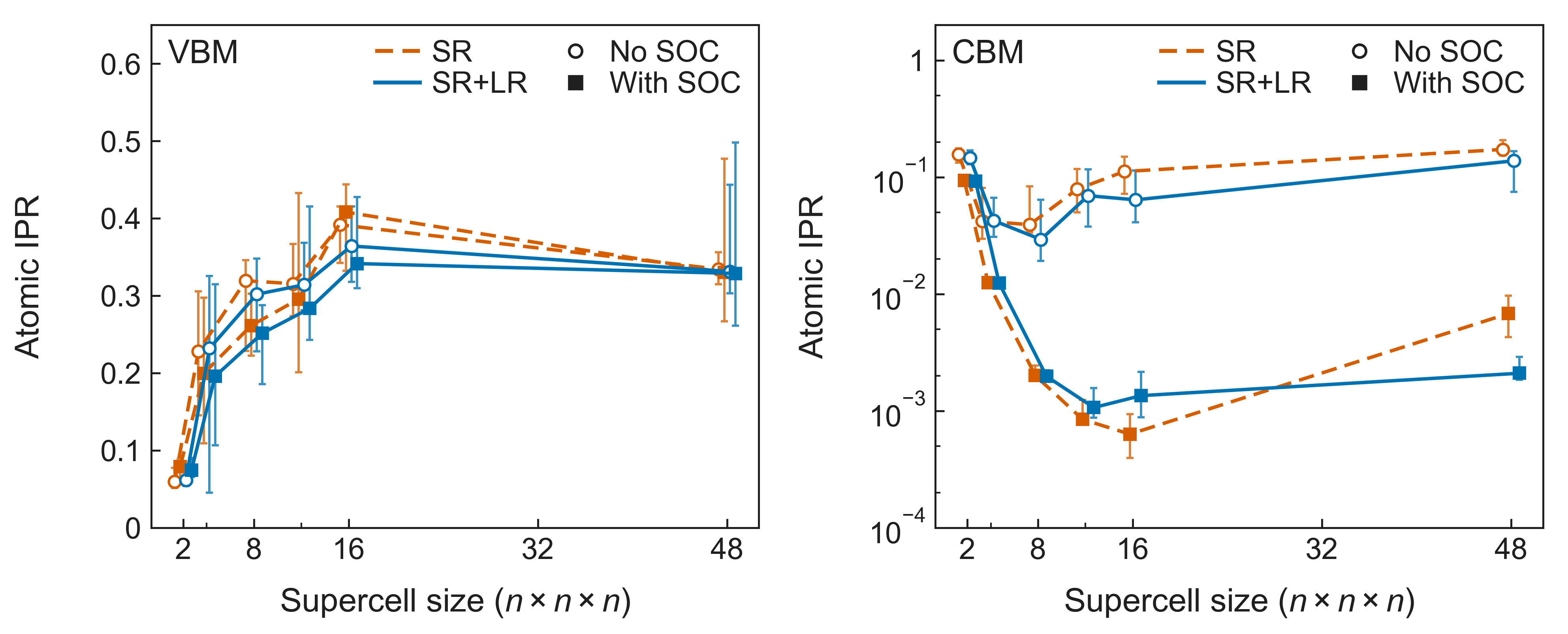}
    \caption{\textbf{Supercell-size dependence of
band-edge inverse participation ratios (IPRs).}
Median atomic IPRs of (\textbf{a}) the VBM
and (\textbf{b}) the CBM at the $\Gamma$ point
across sampled MD configurations at 300~K.
Dashed and solid lines represent the SR and
SR+LR models, respectively.
Open circles and filled squares denote
calculations without and with SOC, respectively.
Error bars indicate the 25th--75th percentiles.}
\label{fig:si_neff}
\end{figure}

To characterize their spatial localization, we
calculated the atom-resolved inverse participation
ratio (IPR)~\cite{Ashhab2017}:
\begin{equation}
    \mathrm{IPR}=\sum_i w_i^2.
    \label{eq:si_neff}
\end{equation}
A higher IPR indicates stronger spatial localization.
Figure~\ref{fig:si_neff} shows the supercell-size
dependence of the median IPRs obtained from the
sampled MD configurations.
The VBM maintains relatively high IPR values as
the supercell size increases, regardless of SOC
and the choice of Hamiltonian model.
Without SOC, the CBM IPRs of both models are
consistent with localized states.
With SOC, the CBM IPRs initially decrease with
increasing supercell size but subsequently increase
in both models, indicating the emergence of
localized CBM states in larger supercells.

\subsection{Spatial distributions of onsite energies}
\label{sec:si_onsite_distributions}

\begin{figure}[htbp]
    \centering
    \includegraphics[width=0.90\linewidth]
    {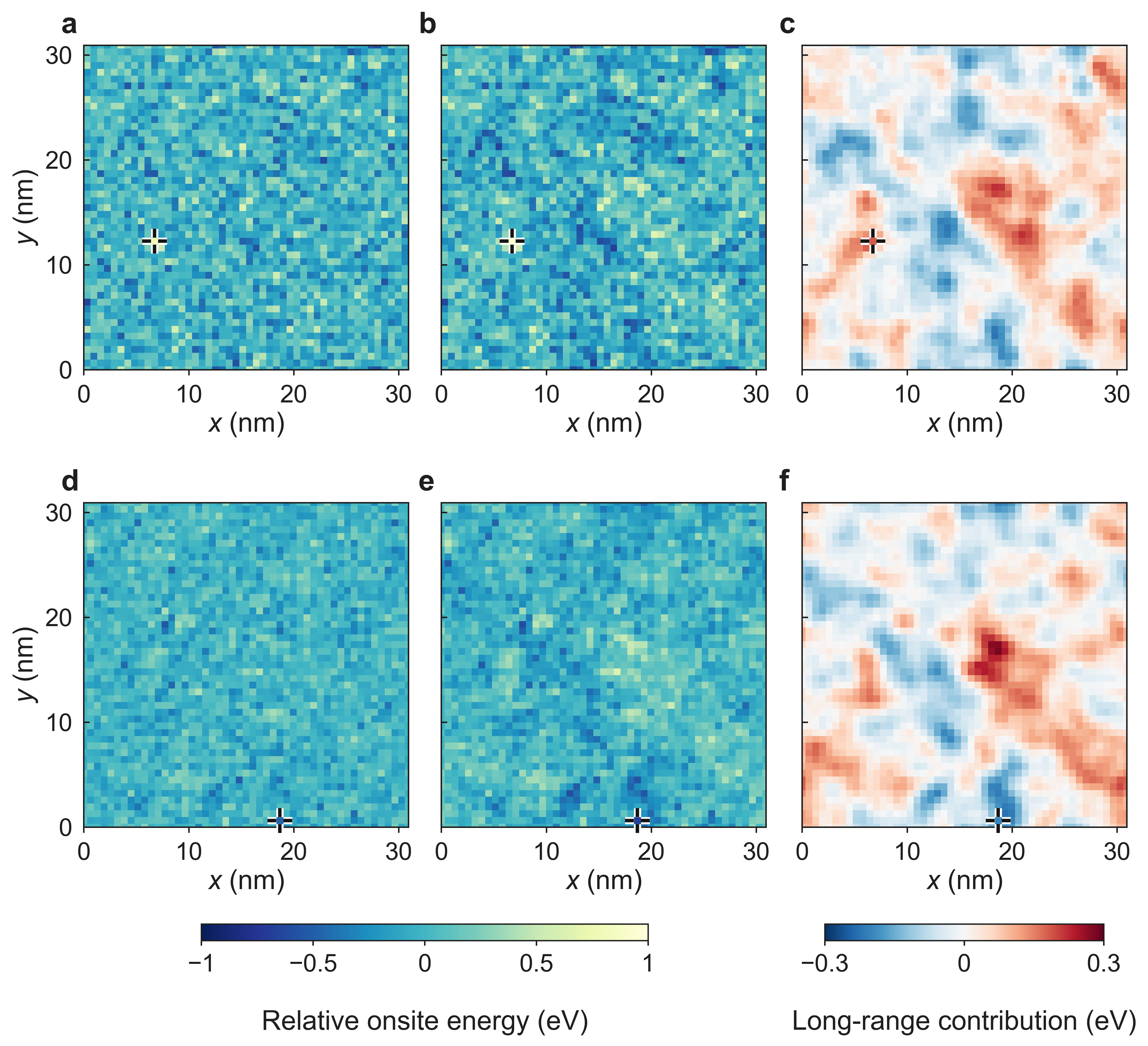}
\caption{
Spatial distributions of relative onsite energies
and their long-range contributions in a
$48\times48\times48$ MAPbI$_3$ supercell at 300~K.
The top and bottom rows correspond to the $xy$
lattice layers containing the VBM and CBM
probability maxima (marked by crosses) in the
SR+LR model, respectively.
The first column shows the short-range part of
the relative onsite energies, the second column
shows the relative onsite energies including
the long-range contribution, and the third column
shows the long-range contribution itself.
All quantities are obtained from the SR+LR model.
}
\label{fig:si_onsite_comparison}
\end{figure}

Figure~\ref{fig:si_onsite_comparison} shows the spatial
distributions of the relative onsite energies and
their long-range contributions for a
$48\times48\times48$ supercell at 300~K without SOC.
The short-range and long-range contributions were
obtained from the trained SR+LR model.
For each atom, the diagonal matrix elements
corresponding to its three $p$ orbitals were first
averaged.
The relative short-range and total onsite energies
were then obtained by subtracting the species-specific
mean short-range onsite energies over the entire
supercell.
For visualization, the atomic positions were mapped
onto the corresponding high-symmetry sites of the
perovskite lattice.

\FloatBarrier
\section{Site-resolved spin--orbit coupling prediction}
\label{sec:si-5-2}

Adding atomic on-site spin--orbit coupling (SOC) to a
scalar-relativistic Wannier Hamiltonian is an established
approximation in lead-halide perovskite tight-binding
models~\cite{Apergi2023WannierSOC}.
The applicability of post-self-consistent SOC treatments
has also been systematically investigated
\cite{Huhn2017PostSCFSOC}.

We extracted the SOC coefficients from the
$6\times6$ on-site spinor $p$ blocks $B_i$
obtained from 1,200 fully relativistic DFT--Wannier
calculations (50 configurations from each of
24 temperature--pressure trajectories). The SOC coefficient was obtained by least-squares
fitting to the known $p$-orbital SOC matrix
$K=\mathbf L\cdot\mathbf S$ (with $\hbar=1$):
\begin{equation}
    \lambda_i^{\mathrm{ref}}
    =
    \frac{\mathrm{Re}\,\mathrm{Tr}(K^\dagger B_i)}
    {\mathrm{Tr}(K^\dagger K)},
    \qquad
    \mathrm{Tr}(K^\dagger K)=3.
    \label{eq:si_soc_lambda_extraction}
\end{equation}
The spin-independent component of $B_i$ is orthogonal
to $K$ under the Frobenius inner product and therefore
does not contribute to the fitted SOC coefficient.

\begin{figure}[htbp]
    \centering
    \includegraphics[width=\linewidth]
    {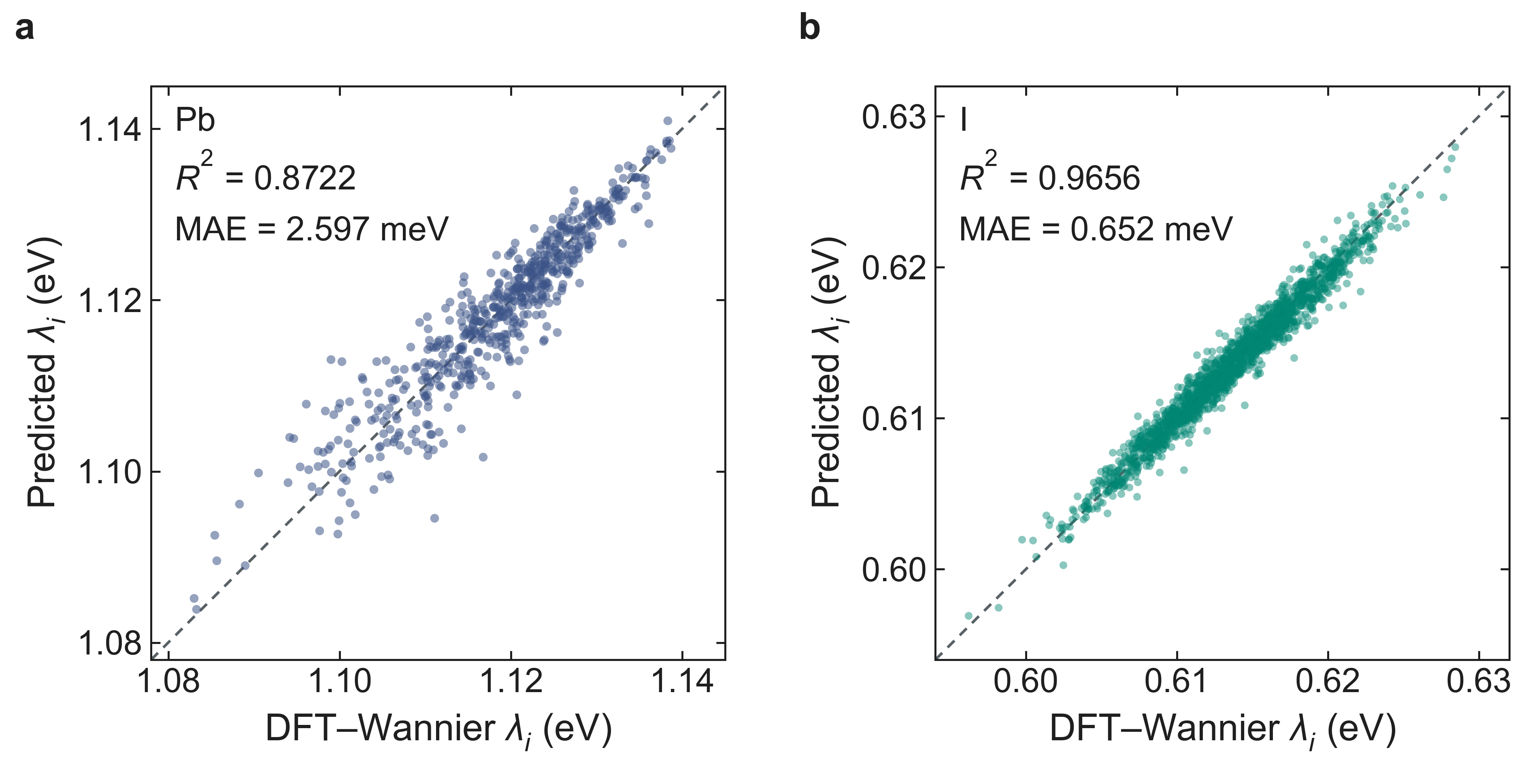}
    \caption{\textbf{Prediction of site-resolved SOC
    coefficients.}
    Comparison between DFT--Wannier and predicted SOC
coefficients $\lambda_i$ for (\textbf{a}) Pb and
(\textbf{b}) I in the test set.}
    \label{fig:si_soc_lambda}
\end{figure}

The resulting SOC coefficients were
$1.1220\pm0.0104$ and $0.6136\pm0.0043$~eV
(mean $\pm$ standard deviation) for Pb and I,
respectively. A site-resolved prediction head trained
on frozen scalar-Hamiltonian features from the SR+LR model achieved test
MAEs of 2.60 and 0.65~meV, with corresponding $R^2$
values of 0.8722 and 0.9656, respectively.
Three entire trajectories (150 configurations) were
held out for testing (Fig.~\ref{fig:si_soc_lambda}).

The SOC-corrected Hamiltonian is constructed as
\begin{equation}
    H^{\mathrm{SOC}}(\mathbf k)
    =
    H^{\mathrm{scalar}}(\mathbf k)\otimes I_2
    +
    \sum_{i:\,Z_i\in\{\mathrm{Pb},\mathrm{I}\}}
    \hat{\lambda}_i\mathbf L_i\cdot\mathbf S_i,
    \label{eq:si_soc_effective_hamiltonian}
\end{equation}
where $Z_i$ denotes the chemical species of atom $i$,
and $\mathbf L_i\cdot\mathbf S_i$ acts on the
on-site $p$-orbital spinor subspace of atom $i$. For a given atomic configuration, the same
site-resolved SOC coefficients were used for
both the SR and SR+LR Hamiltonians.

\begin{figure}[htbp]
    \centering
    \includegraphics[width=\linewidth]
    {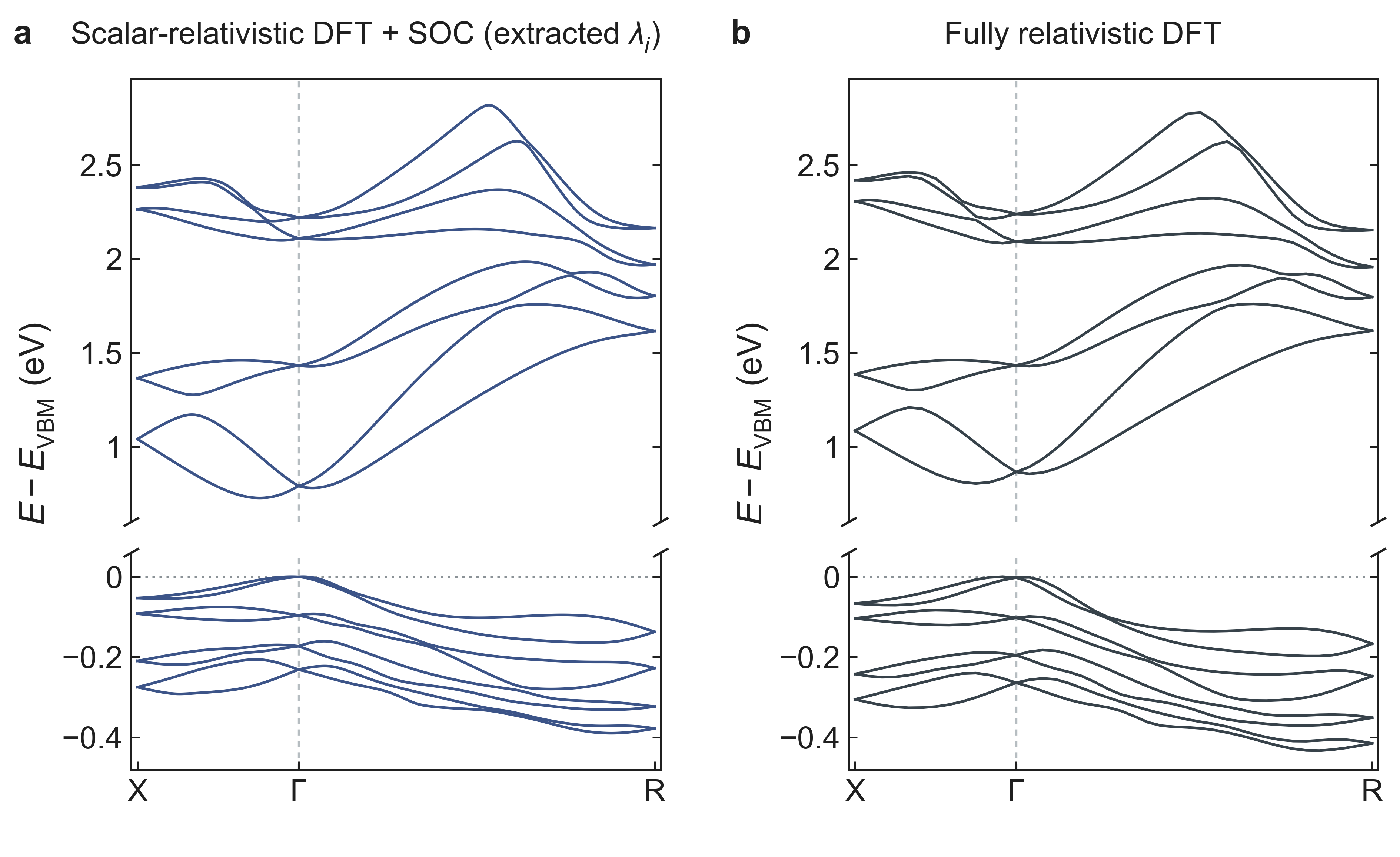}
    \caption{\textbf{Comparison of band structures
    with SOC.}
(\textbf{a}) Scalar-relativistic DFT--Wannier
band structure with added on-site SOC using the
extracted coefficients $\lambda_i$.
    (\textbf{b}) Fully relativistic DFT band structure
    of the same configuration.
    The band structures are plotted along the
    X--$\Gamma$--R path, with energies referenced
    to their respective valence-band maxima.}
    \label{fig:si_soc_bands}
\end{figure}

Figure~\ref{fig:si_soc_bands} compares Wannier band
structures obtained by adding on-site SOC using the
extracted coefficients with those obtained from
fully relativistic DFT.
Since the pseudopotentials used in the scalar-relativistic
calculations do not have fully relativistic counterparts,
we employed optimized norm-conserving
pseudopotentials~\cite{Rappe1990Optimized} for the
fully relativistic calculations, explicitly including
the Pb $5d$ and I $4d$ semicore states.
Despite the differences in pseudopotentials and
valence spaces, the band structures are in good agreement.

\FloatBarrier
\section{Dynamic variations of long-range onsite
energies}

To investigate the temperature and supercell-size dependence of
long-range electrostatic variations, we analyzed the
long-range contributions to Pb onsite
energies predicted by the SR+LR model along MD
trajectories.
All simulations were performed in the NVT ensemble
with a time step of 0.5~fs and a Nos\'e--Hoover chain
thermostat~\cite{Martyna1992Chains} with a chain length of three and a damping
time of 50~fs.

For the temperature-dependent calculations,
$8\times8\times8$ supercells were simulated at
280, 320, 360, and 400~K for 20~ps, using fixed
volumes obtained from the corresponding NPT
trajectories.
For the size-dependent calculations, cubic supercells
ranging from $2\times2\times2$ to $48\times48\times48$
were simulated at 300~K with a fixed volume of
267.158~\AA$^3$ per formula unit.
For each supercell up to $16\times16\times16$,
100 configurations were sampled at 0.1~ps intervals
over a 10~ps equilibrium sampling window.
For the $48\times48\times48$ supercell,
10 configurations were sampled at 0.2~ps intervals
from the equilibrium trajectory.

The long-range onsite-energy contribution at Pb site $i$ in
configuration $m$ is
\begin{equation}
    V_{im}^{\mathrm{LR}}
    =
    -\Phi_i^{\mathrm{LR}}(t_m),
    \label{eq:si_pb_lr_correction}
\end{equation}
where $\Phi_i^{\mathrm{LR}}(t_m)$ is the effective
long-range site potential defined in
Eq.~\eqref{eq:si_lr_potential_final}.
To quantify the dynamic variations, we subtract
the time average of this long-range contribution at each
Pb site,
\begin{equation}
    \overline{V}_i^{\mathrm{LR}}
    =
    \frac{1}{M}
    \sum_{m=1}^{M}V_{im}^{\mathrm{LR}},
\end{equation}
and calculate the root-mean-square fluctuation as
\begin{equation}
    \sigma_{\mathrm{dyn}}^{\mathrm{Pb}}
    =
    \sqrt{
        \frac{1}{MN_{\mathrm{Pb}}}
        \sum_{i=1}^{N_{\mathrm{Pb}}}
        \sum_{m=1}^{M}
        \left(
            V_{im}^{\mathrm{LR}}
            -
            \overline{V}_i^{\mathrm{LR}}
        \right)^2
    },
    \label{eq:si_pb_dynamic_fluctuation}
\end{equation}
where $M$ is the number of sampled configurations
and $N_{\mathrm{Pb}}$ is the number of Pb sites for each configuration.

\begin{figure}[htbp]
    \centering
    \includegraphics[width=\linewidth]
    {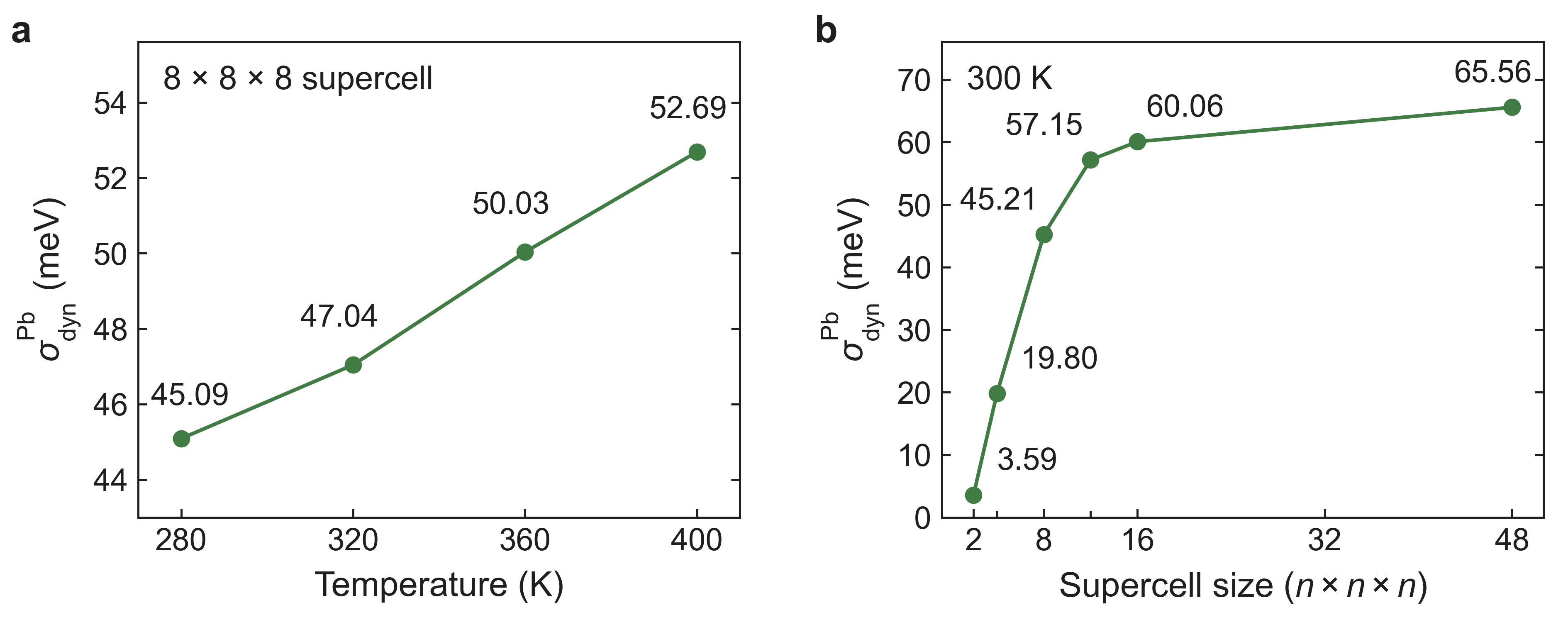}
    \caption{\textbf{Dynamic variations of the long-range contribution to Pb onsite energies.}
    (\textbf{a}) Temperature dependence for the
    $8\times8\times8$ supercell.
    (\textbf{b}) Supercell-size dependence at 300~K.
    The root-mean-square fluctuation
    $\sigma_{\mathrm{dyn}}^{\mathrm{Pb}}$
    is defined in
    Eq.~\eqref{eq:si_pb_dynamic_fluctuation}.}
    \label{fig:si_lr_fluctuation}
\end{figure}

As shown in Fig.~\ref{fig:si_lr_fluctuation},
$\sigma_{\mathrm{dyn}}^{\mathrm{Pb}}$ increases from
45.09 to 52.69~meV as the temperature increases
from 280 to 400~K for the $8\times8\times8$
supercell.
At 300~K, it increases from 3.59 to 65.56~meV as
the supercell size increases from $2\times2\times2$
to $48\times48\times48$, with a weaker size
dependence at larger supercell sizes.

\FloatBarrier
\section{Validation of Wannier position-operator matrix elements}
\label{sec:si_position_operator}

The optical calculations require the position-operator
matrix elements in the Wannier basis,
\begin{equation}
    r_{mn}^{a}(\mathbf R)
    =
    \langle w_{m\mathbf 0} |
    \hat r_a |
    w_{n\mathbf R} \rangle,
    \label{eq:si_position_operator}
\end{equation}
where $a$ denotes the Cartesian component and
$\mathbf R$ is the lattice translation.

\begin{figure}[htbp]
    \centering
    \includegraphics[width=\textwidth]
    {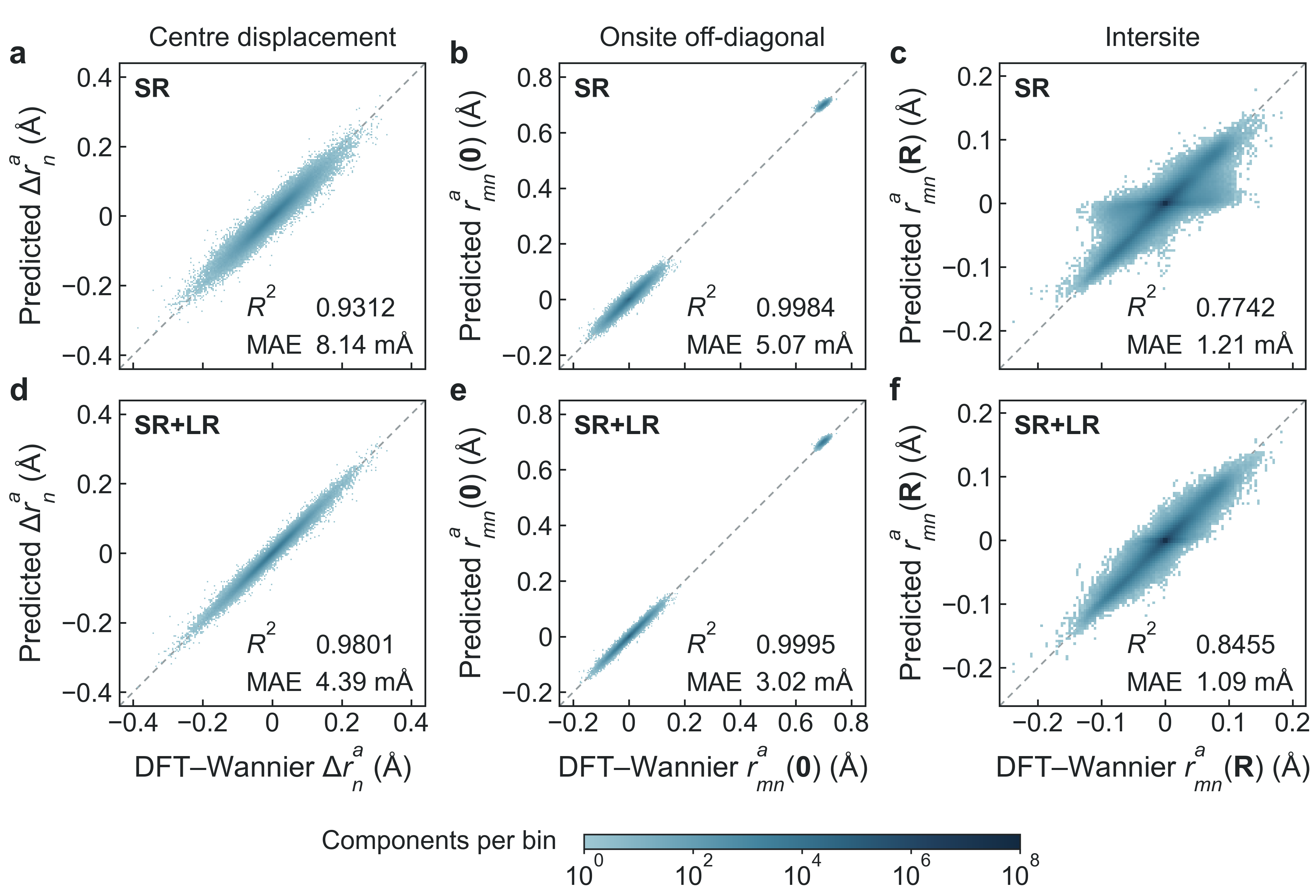}
\caption{\textbf{Prediction of Wannier
position-operator matrix elements.}
Comparison between DFT--Wannier reference values
and predictions from the SR (\textbf{a--c}) and
SR+LR (\textbf{d--f}) models in the test set.
The three columns show the Cartesian components of
Wannier centre displacements (\textbf{a,d}),
onsite off-diagonal matrix elements (\textbf{b,e}),
and intersite matrix elements (\textbf{c,f}).
The MAE and coefficient of determination ($R^2$)
are indicated in each panel.
Colors indicate the number of components per
bin on a logarithmic scale.
Dashed lines indicate perfect agreement.}
    \label{fig:si_position_operator}
\end{figure}

The prediction accuracy of the SR and SR+LR models
was evaluated on an independent test set for three
categories: Wannier centre displacements relative
to their host atoms under periodic boundary conditions,
onsite off-diagonal matrix elements, and intersite
matrix elements.
As shown in Fig.~\ref{fig:si_position_operator},
the corresponding MAEs are 8.14, 5.07, and
1.21~m\AA{} for SR and 4.39, 3.02, and
1.09~m\AA{} for SR+LR, respectively.
Both models accurately reproduce the position-operator
matrix elements, with the SR+LR model achieving
lower MAEs and higher $R^2$ values in all three
categories.

\FloatBarrier
\section{Optical absorption calculations and absorption-edge analysis}
\label{sec:si_optical_edge}

\subsection{Optical absorption calculation}
\label{sec:si_optical_method}

Optical absorption spectra were calculated within the
independent-particle approximation using the predicted
Wannier Hamiltonian and position-operator matrices.
Since SOC is introduced in the scalar-relativistic
Wannier basis, the predicted position-operator
matrices are extended to spin space as
$\mathbf r^a(\mathbf R)\otimes\mathbf I_2$,
where $a\in\{x,y,z\}$ denotes the Cartesian direction
and $\mathbf I_2$ is the $2\times2$ identity matrix.

The interband position matrix elements were evaluated
following the Wannier interpolation
formalism~\cite{Ibanez2022Optical}:
\begin{equation}
    r^a_{vc}
    =
    U_v^\dagger A^{\mathrm W,a}U_c
    +
    \frac{i}{\Delta_{vc}}
    U_v^\dagger
    \frac{\partial H^{\mathrm{SOC}}}{\partial k_a}
    U_c,
    \label{eq:si_optical_dipole}
\end{equation}
where $U_v$ and $U_c$ are the normalized eigenvectors
of the SOC Hamiltonian $H^{\mathrm{SOC}}(\mathbf k)$
corresponding to the valence and conduction bands,
respectively, and $\Delta_{vc}=\epsilon_c-\epsilon_v$
is the transition energy.
The Wannier-gauge Berry connection matrix
$\mathbf A^{\mathrm W,a}(\mathbf k)$ is obtained by
Fourier transforming the predicted position-operator
matrices and extending them to spin space,
\begin{equation}
    \mathbf A^{\mathrm W,a}(\mathbf k)
    =
    \left[
        \sum_{\mathbf R}
        e^{i\mathbf k\cdot\mathbf R}
        \mathbf r^a(\mathbf R)
    \right]\otimes\mathbf I_2,
    \label{eq:si_optical_berry}
\end{equation}
where $\mathbf R$ is a lattice translation vector.

The diagonal components of the complex relative
dielectric tensor are calculated within the
independent-particle approximation, assuming fully
occupied valence bands and empty conduction bands,
as~\cite{Gajdos2006Optics}:
\begin{equation}
    \varepsilon_{aa}(E)
    =
    1+
    \frac{e^2}{\varepsilon_0\Omega}
    \sum_{\mathbf k}w_{\mathbf k}
    \sum_{v,c}
    \frac{2\Delta_{vc}|r^a_{vc}|^2}
    {\Delta_{vc}^2-(E+i\eta)^2},
    \label{eq:si_optical_dielectric}
\end{equation}
where $E$ is the photon energy, $e$ is the elementary
charge, $\varepsilon_0$ is the vacuum permittivity,
$\Omega$ is the supercell volume,
$w_{\mathbf k}$ is the normalized $k$-point weight
($\sum_{\mathbf k}w_{\mathbf k}=1$), and $\eta$ is
the Lorentzian half-width at half-maximum.
The configuration and $\mathbf k$ indices are
omitted where unambiguous.

The absorption coefficients were calculated from
the diagonal components of the complex dielectric
tensor~\cite{Fox2010Optical} and subsequently
averaged over the three Cartesian directions
and all sampled configurations:
\begin{equation}
    \bar{\alpha}(E)
    =
    \frac{2E}{3N_s\hbar c}
    \sum_{s=1}^{N_s}
    \sum_{a=x,y,z}
    \operatorname{Im}
    \sqrt{\varepsilon_{aa,s}(E)},
    \label{eq:si_optical_alpha}
\end{equation}
where $s$ indexes the atomic configurations,
$N_s$ is the number of sampled configurations,
and $c$ is the speed of light in vacuum.

\subsection{Configurational sampling and computational parameters}
\label{sec:si_optical_parameters}

Atomic configurations were sampled from NVT
trajectories at 300~K for the $2\times2\times2$,
$4\times4\times4$, and $8\times8\times8$
MAPbI$_3$ supercells, with a fixed volume of
267.158~\AA$^3$ per formula unit.
The corresponding $\Gamma$-centered $k$ meshes
were $12\times12\times12$, $6\times6\times6$,
and $3\times3\times3$, respectively, ensuring
the same reciprocal-space sampling density.

The spinor Hamiltonian was fully diagonalized
at each $k$ point, and all transitions
between occupied and unoccupied states within
the Wannier basis were included without an
additional spin-degeneracy factor.
A Lorentzian broadening with a half-width at
half-maximum of 10~meV and a transition-energy bin width
of 0.2~meV were used.
The near-edge absorption spectra were calculated
from 0.2 to 1.2~eV at 1~meV intervals.

To investigate the influence of incorporating
long-range electrostatics, the optical spectra of
the $8\times8\times8$ supercell were calculated
using the SR and SR+LR models for identical
atomic configurations.

\subsection{Absorption-edge analysis}
\label{sec:si_optical_edge_analysis}

The absorption edge was analyzed using the
direct-transition Tauc representation
$Y(E)=[E\bar{\alpha}(E)]^2$~\cite{Chen2018}.
The first upward crossing of
$Y_0=10^8$~eV$^2$\,cm$^{-2}$
within 0.6--1.1~eV defines $E_{\mathrm{cut}}$.
A least-squares linear fit $Y=mE+b$ over the
preceding 20~meV interval yields the local
Tauc intercept $E_{\mathrm T}=-b/m$.

For comparison, the fundamental gap of each
configuration was evaluated on the corresponding
optical $k$ mesh as
$E_g=\min_{\mathbf k}\epsilon_{c\mathbf k}
-\max_{\mathbf k}\epsilon_{v\mathbf k}$,
where $c$ and $v$ denote the lowest conduction
and highest valence states, respectively.

As shown in Fig.~\ref{fig:optical_lr} of the main text, the electronic band gaps predicted by both models
decrease with increasing supercell size, with the
SR+LR model tending to yield smaller band gaps
for larger supercells.
For the $8\times8\times8$ supercell, despite the
difference in the electronic band gaps, the two
models yield nearly identical near-edge absorption
spectra and local Tauc intercepts.

\begin{figure}[htbp]
    \centering
    \includegraphics[width=\linewidth]
    {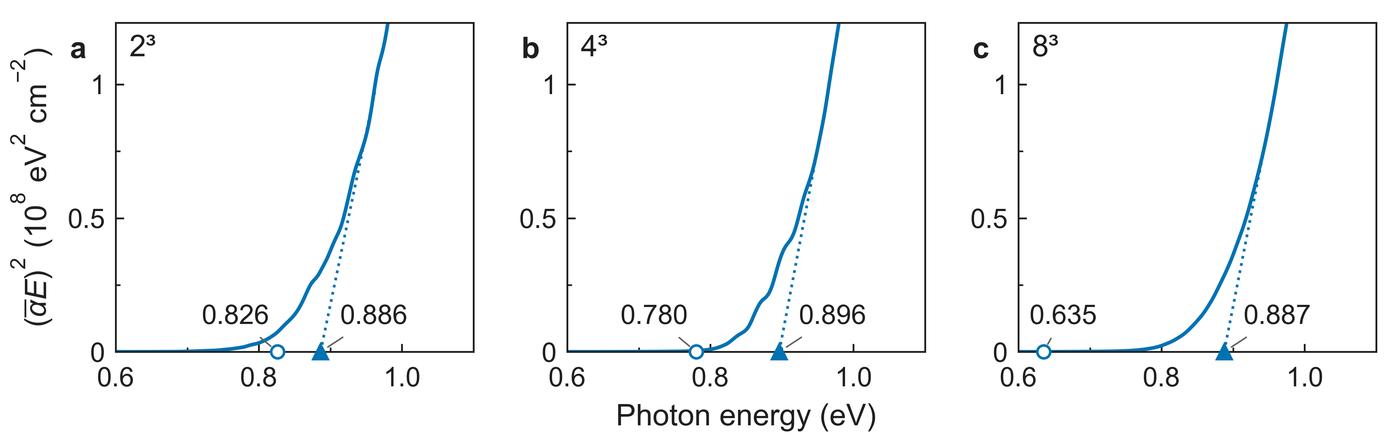}
    \caption{\textbf{Supercell-size dependence of the
    absorption edge at 300~K.}
Tauc spectra obtained from the averaged absorption
coefficients calculated using the SR+LR model
with SOC for (\textbf{a}) $2\times2\times2$,
(\textbf{b}) $4\times4\times4$, and
(\textbf{c}) $8\times8\times8$ supercells,
using 50, 10, and 10 configurations, respectively.
    Open circles and filled triangles indicate
    mean fundamental gaps and local Tauc intercepts,
    respectively.
    Dotted lines represent linear fits extrapolated
    to $Y=0$.}
    \label{fig:si_optical_size}
\end{figure}

Figure~\ref{fig:si_optical_size} shows the
Tauc spectra obtained with the SR+LR model
for three supercell sizes.
The local Tauc intercepts are 0.886, 0.896,
and 0.887~eV for the $2\times2\times2$,
$4\times4\times4$, and $8\times8\times8$
supercells, respectively.
Despite the decrease in the electronic band gap
with increasing supercell size, the local Tauc
intercepts exhibit a much weaker size dependence.

The local Tauc intercept depends on the
fitting protocol and spectral broadening
and is therefore used as a descriptor of
the absorption edge rather than a unique
optical band gap~\cite{Klein2023Tauc}.

\FloatBarrier
\section{Supercell-size dependence of band gaps without SOC}
\label{sec:si_gap_without_soc}

\begin{figure}[!htbp]
    \centering
    \includegraphics[width=0.65\linewidth]
    {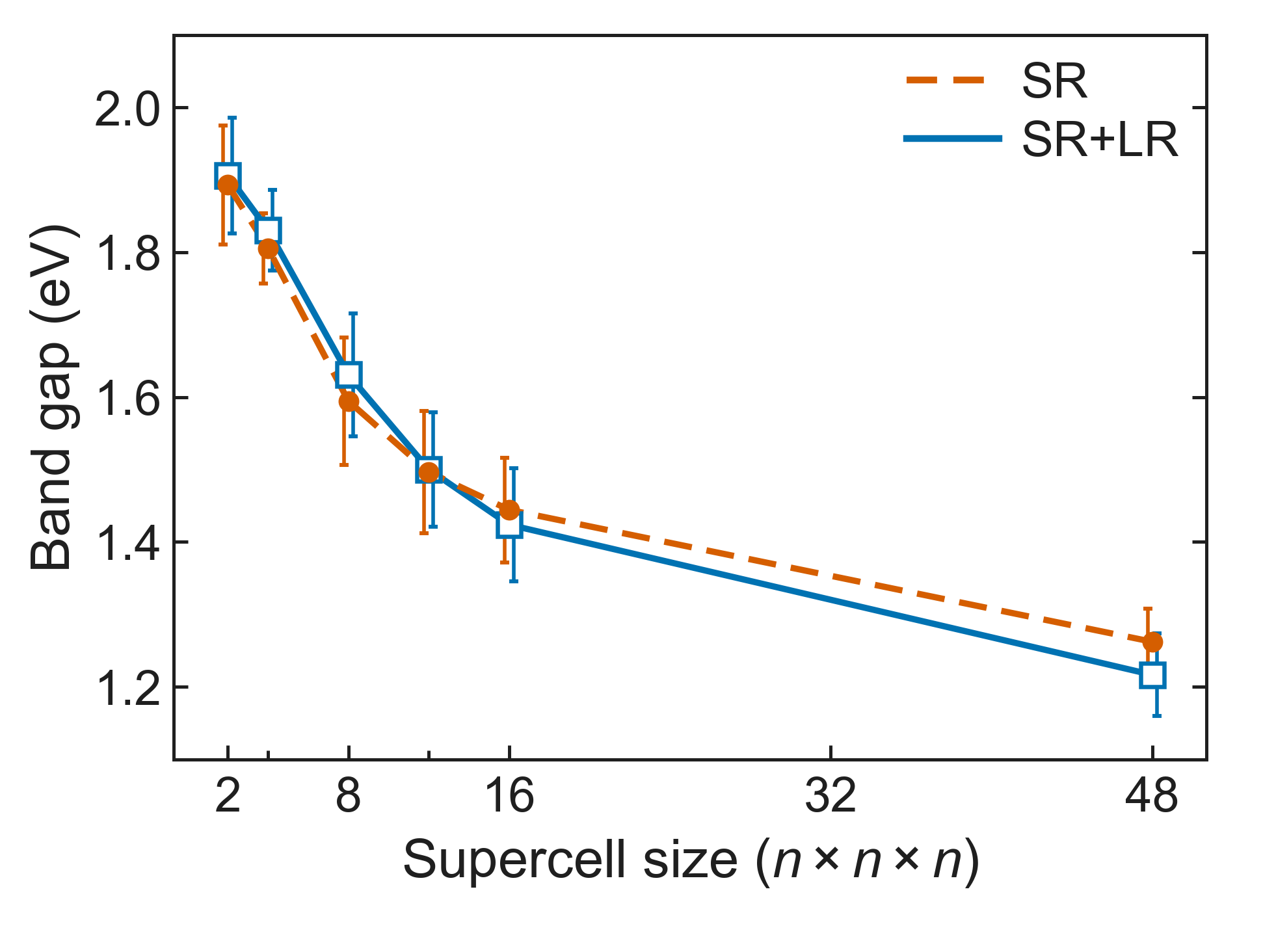}
    \caption{\textbf{Supercell-size dependence of
    band gaps without SOC.}
    Mean band gaps calculated using the SR and
    SR+LR models at 300~K.
    Error bars indicate the standard deviations
    of band gaps across sampled configurations.}
    \label{fig:si_gap_without_soc}
\end{figure}

Figure~\ref{fig:si_gap_without_soc} shows the
supercell-size dependence of the mean band gaps
at 300~K without SOC.
The band gaps predicted by the SR and SR+LR
models are generally similar and decrease with
increasing supercell size.
However, the SR+LR model tends to yield smaller
band gaps for larger supercells, consistent with
the size-dependent behavior observed in the
presence of SOC.

Notably, the band gaps predicted for large supercells
are smaller than experimentally reported
values~\cite{Davies2018BandGap}.
In addition to the limitations of the PBE functional,
this discrepancy may partly arise from the greater
occurrence of rare structural and electrostatic
fluctuations in large thermally disordered systems.
Such fluctuations may give rise to band-edge states
with low spectral weight.
The low density of states near the band edges can
complicate their experimental
determination~\cite{Endres2016}.
Our calculated absorption spectra also show that
the optical absorption edge is less sensitive to
supercell size than the electronic band gap.

\FloatBarrier

\end{document}